\documentclass[onecolumn,showkeys,preprintnumbers,aps,a4paper,amssymb,prd,superscriptaddress,nofootinbib]{revtex4-2}
\usepackage{comment}
\usepackage{graphicx}
\usepackage{epsf}
\usepackage{bm}
\usepackage{amsmath}
\usepackage{amsfonts}
\usepackage{amssymb}
\usepackage{epstopdf}
\usepackage{color}
\usepackage[dvipsnames]{xcolor}
\usepackage{verbatim}
\usepackage{multirow}
\usepackage{soul}
\usepackage{physics}
\usepackage{bm}
\usepackage{graphicx}
\usepackage[dvipsnames]{xcolor}

\usepackage[width=0.00cm, height=0.00cm, left=1.50cm, right=1.50cm, top=2.00cm, bottom=2.00cm]{geometry}
\usepackage{microtype}
\usepackage{lmodern}

\usepackage[colorlinks = true,
linkcolor = teal,
urlcolor  = teal,
citecolor = teal,
anchorcolor = blue]{hyperref}
\usepackage[capitalize]{cleveref}
\usepackage[normalem]{ulem}
\usepackage{enumitem}
\usepackage{booktabs}

\usepackage{lipsum}

\makeatletter\let\expandableinput\@@input\makeatother

\definecolor{editred}{RGB}{190,0,70}
\definecolor{darkgreen}{RGB}{0,90,0}

\begin{document}
\begin{center}
		\vspace{0.4cm} {\large{\bf Testing Starobinsky $f(R)$ Gravity with DESI-DR2, BBN, and  Type Ia Supernovae Data
}} \\
		\vspace{0.4cm}
		\normalsize{Archana Dixit$^1$, Saurabh Verma$^2$, Anirudh Pradhan$^3$, M. S. Barak$^4$ }\\
		\vspace{5mm}
		
        \normalsize{$^{1}$ Department of Mathematics, Gurugram University, Gurugram, Haryana-122505, India\\
        	
		  \normalsize{$^{2,4 }$ Department of Mathematics, Indira Gandhi University, Meerpur, Haryana 122502, India }\\
	
		\normalsize{$^{3 }$ Centre for Cosmology, Astrophysics and Space Science (CCASS), GLA University, Mathura-281406, Uttar Pradesh, India}\\ 

		\vspace{2mm}
		 $^1$Email address: archana.ibs.maths@gmail.com\\
		$^2$Email address: saurabh.math.rs@igu.ac.in\\
       	$^3$Email address: pradhan.anirudh@gmail.com\\
        $^4$Email address: ms\_barak@igu.ac.in\\}
\end{center}

 
\maketitle
%
{\bf Abstract}:
In this work, we present observational constraints 
on the Starobinsky $f(R)$ gravity using the recently combined set of observations: DESI BAO DR2, Big Bang Nucleosynthesis (BBN), Cosmic Chronometer (CC), and four type-Ia supernovae catalogs,  Pantheon Plus (PP), Pantheon Plus SH0ES (PPS), Union3, and DESY5.  The distortion parameter $b$ of the Starobinsky model, which measures the departure from GR$+\Lambda$ (the $\Lambda$CDM limit), is restricted to the physically viable domain $0\leq b<3\sqrt3/4\simeq1.30$, set by the existence of a stable late-time de Sitter point, and the sampling is performed over this domain. The background expansion is obtained by solving the exact field equations numerically. Since $b\geq0$, the $\Lambda$CDM limit $b=0$ lies on the boundary of the parameter space, so we quote shortest $68\%$ credible intervals and define all statements about $b=0$ explicitly. For PPS the $68\%$ interval reaches the boundary ($b=0.278^{+0.075}_{-0.27}$, i.e. the {integrated $68\%$} upper limit $b<0.35$), while for PP, Union3 and DESY5 it does not ($b=0.89^{+0.40}_{-0.12}$, $0.967^{+0.33}_{-0.086}$ and $1.11^{+0.19}_{-0.049}$, respectively); a boundary-aware likelihood-ratio test gives one-sided significances of $2.3\sigma$, $2.7\sigma$ and $4.1\sigma$ for PP, Union3 and DESY5 (none for PPS). For these three combinations the upper $68\%$ limit coincides with the viability limit, so that the posteriors rise towards the boundary of the allowed domain. The Hubble constant depends on the supernova sample: $H_0=69.73^{+0.53}_{-0.45}$ km s$^{-1}$ Mpc$^{-1}$ for PPS, while the other combinations give $67.36$--$67.61$ km s$^{-1}$ Mpc$^{-1}$, consistent with Planck 2018 but lower than the $\Lambda$CDM values obtained from the same data. We further employ a cosmographic approach to characterize the kinematic state of the universe, constraining the deceleration $q_0$, jerk $j_0$, and snap $s_0$ parameters alongside $b$ for each dataset combination. These parameters are consistent with the $\Lambda$CDM values for PPS, whereas for PP, Union3, and DESY5 they are displaced towards less negative $q_0$ and sub-unity $j_0$, following the preference for $b>0$; the two-dimensional posterior contours in the $(b,\,\mathrm{cosmographic\ parameter})$ planes narrow sharply as $b\to0$, reflecting the fact that the cosmographic parameters approach their $\Lambda$CDM values only in the  $\Lambda$CDM limit. A dedicated model-comparison analysis (AIC, BIC, and Bayesian evidence) is carried out with the exact background and the viable prior: the information criteria favour $\Lambda$CDM for PPS, give no clear preference for PP, mildly favour the Starobinsky model for Union3 ($\Delta{\rm BIC}=-2.8$), and favour it for DESY5 ($\Delta\chi^2_{\min}=-16.5$, $\Delta{\rm BIC}=-8.9$). The Bayesian evidence, computed with finite flat priors including $b\in[0,3\sqrt3/4)$, gives $2\ln B=4.2$, $-2.2$, $5.1$ and $13.1$ for PP, PPS, Union3 and DESY5. These values depend on the prior on $b$: only for DESY5 does the evidence for the Starobinsky model persist for all tested priors ($\ln B=+2.4$ to $+6.6$), while for PP and Union3 it ranges from inconclusive to positive, and we do not draw physical conclusions from the Bayes factors alone.


\section{Introduction}
Observational astronomy underpins contemporary cosmology: measurements of temperature anisotropies in the cosmic microwave background, together with tracers of the expansion history over cosmic time, have been central to our current understanding of the Universe. In 1998, a photometric study of Type Ia supernovae (SNe Ia) \cite{r1, r2} showed strong evidence for an unanticipated event: the expansion of the universe is accelerating. This discovery fundamentally reshaped subsequent cosmological research. This empirical finding goes against what orthodox cosmology models would assume, hence we need to include unusual fluid components in the gravitational field equations. Since then, two main theoretical techniques have been utilized to make sure that theory matches up with what we see. In the first, we get several dark energy (DE) models by modifying the matter-energy makeup of the universe while keeping the way gravity works in Einstein's general relativity (GR) \cite{r3, r4, r5, r6, r7, r8}. The second method, called "Modified Gravity" (MG) theories \cite{r9, r10, r11, r12, r13, r14, r15, r16, r17, r18}, looks at changes to the structure of GR itself. There has been extensive research evaluating DE and MG models over the last several years, using both theoretical frameworks and observational datasets \cite{r4, r6, r7, r9, r10, r11, r12, r13, r14, r15, r16, r17, r18}.\\

The $\Lambda$ Cold Dark Matter ($\Lambda$CDM) model is a way of thinking about how the universe is built and how it changes over time. It has shown remarkable agreement with a wide range of cosmological datasets. This seemingly successful paradigm, however, is not without its shortcomings, as it confronts both entrenched theoretical challenges and an increasing number of significant empirical inconsistencies. The cosmology community has been quite interested in the problems around the Hubble constant, $H_0$. The SH0ES collaboration's direct measurements at low redshifts~\cite{r19,r20} do not match the value found by looking at the Planck 2018 cosmic microwave background (CMB) power spectra under the assumption of a $\Lambda$CDM cosmology~\cite{r21}. The difference is statistically significant at a level greater than $5\sigma$. The extent of this mismatch raises doubts about whether the current mainstream model of cosmology fully encompasses the complexity of the universe's expanding history. A lot of theoretical work has been done to suggest different cosmological frameworks in response to this unresolved tension~\cite{r22,r23,r24,r25,r26,r27,r28,r29,r30}. There are also several review articles that summarize the progress made in this area~\cite{r31,r32,r33,r34}. Since the discrepancy is difficult to fully attribute to unaccounted systematic errors, the notion that physics beyond the $\Lambda$CDM paradigm may be required to resolve the existing tension has been widely considered (see Refs.~\cite{r35, r31, r32} and references therein). A separate but connected line of questioning argues that the apparent $H_0$ disparity may be due, at least in part, to a problem with how the absolute magnitude of Type Ia supernovae, $M_B$~\cite{r36, r37}, is measured. The $H_0$ value provided by SH0ES is essentially related to this calibration, thus any systematic misalignment in $M_B$ will unavoidably propagate into the estimated rate of cosmic expansion. Constraints obtained via the inverse distance ladder, based on CMB measurements of the sound horizon, indicate a supernova absolute magnitude of $M_B = -19.401 \pm 0.027$~\cite{r38}. In contrast, Cepheid-calibrated supernova observations from the SH0ES team yield $M_B = -19.244 \pm 0.037$~\cite{r37}. The resultant difference between these two independent measurements is statistically significant at $3.4\sigma$. This has led several authors~\cite{r36, r37, r39, r40} to advocate for a reframing of the problem, wherein resolving the 
$M_B$ discrepancy is treated as a primary objective, especially in light of the fact that Cepheid-based distance indicators are inherently designed to constrain this quantity. In this larger framework, researchers have looked into extensions and changes to general relativity as a possible way to ease the $H_0$ tension. Recent overviews may be found in~\cite{r35, r31, r32, r41, r42, r43, r44, r45,r46,s5,s6,s7,s8}. Even if there are a lot of these kinds of ideas, it is still hard to make models that can deal with more than one cosmological strain at the same time~\cite{r35}. This scenario underscores the imperative for innovative theoretical frameworks and supplementary observational methodologies that can autonomously investigate the fundamental cosmic processes.\\

This study focuses on the investigation of modified gravity as a theoretically grounded and empirically verifiable alternative to the conventional $\Lambda$CDM cosmology. Our research focuses on $f(R)$ gravity, which is one of the most interesting and widely studied alternatives to Einstein's general relativity~\cite{r47, r48, r49, r50, r51, r52, r53, r54, r55}. It also shows promise as a way to ease ongoing cosmological tensions~\cite{r56, r57, r58}. The present work constrains the background-level imprint of the extra scalar degree of freedom intrinsic to $f(R)$ theories through the distortion parameter $b$, which directly parametrizes the resulting deviation of the Hubble expansion rate $H(z)$ from $\Lambda$CDM. This same scalar degree of freedom is also expected, in principle, to modify the effective Newtonian gravitational constant $G$ at the local astrophysical level, which could in turn affect the Chandrasekhar mass of white dwarf progenitor stars and hence introduce a redshift-dependent shift in the intrinsic peak luminosity of Type Ia supernovae. This might then cause a shift in the intrinsic peak brightness of Type Ia supernovae that depends on redshift~\cite{r59, r60}.
This mechanism has been argued to introduce a non-trivial modification to the standard 
SNe~Ia distance-luminosity relation, implying that cosmological parameter estimates derived from supernova surveys may be systematically biased when this effect is not properly accounted for, a concern that has been raised and elaborated upon in a growing number of recent studies~\cite{r61, r62, r63, r64, r65}. We emphasize that this $G_{\rm eff}$--Chandrasekhar-mass correction to the SN~Ia luminosity is \emph{not} implemented in the present analysis: the Type Ia supernova compilations used here (Sec.~III) are fit with their standard, unmodified distance-modulus relation, and only the background expansion history $H(z)$ is modified according to the Starobinsky $f(R)$ model constrained through $b$. A fully self-consistent treatment that also incorporates this local-physics correction to the SN~Ia standard candle would be a valuable extension of the present analysis, and we leave it for future work. Guided by these considerations, the central objective of the present analysis is to derive observational bounds on theoretically well-motivated $f(R)$ gravity models through the application of an improved methodological framework and the latest available cosmological datasets. In addition to estimating parameters, we want to rigorously assess the physical ramifications of the resultant limitations, with a specific focus on their impact on the enduring $H_0$ tension.\\

Cosmography is a method of studying the history of the expansion of the Universe without using any particular theory of gravity or any particular matter content. This is done by developing a purely kinematic description of the evolution of the universe in time~\cite{r66, r67, r68}. Cosmography is based on the development of a hierarchy of dimensionless parameters via Taylor expansion of the scale factor $a(t)$ about the current epoch. These parameters are $H_0$, {$q_0$,} $j_0$, and $s_0$, which define the kinematic state of the universe irrespective of any theoretical constructions~\cite{r67, r69, r70}. Cosmographic analysis has widely been used to build up the recent expansion history of the Universe, thus giving us important information on dark energy and the likely point of transition to acceleration~\cite{r71, r72, r73}. In $f(R)$ gravity, the main advantage of applying the cosmographic method consists in the possibility of expressing the functional form and derivatives of $f(R)$ directly in terms of kinematical quantities, i.e., the parameters measured from observations, which gives us an opportunity to connect theoretical expectations with observational constraints~\cite{r74, r75, r76}. and therefore to test f(R) gravity models more effectively~\cite{r72, r71}.\\

This is the structure of the rest of the paper. The theoretical framework of $f(R)$ gravity in a cosmic context is presented in Sec.~\ref{s1}, along with an introduction to the particular models taken into consideration in this study. The techniques used for parameter estimate and the observational data used in this study are detailed in Sec.~\ref{s2}. Sec.~\ref{s3} presents the key findings of our study together with a detailed explanation of the resulting observational restrictions.  Sec.~\ref{s3b} presents the statistical model comparison (AIC, BIC and Bayesian evidence). Lastly, Sec.~\ref{s4} is devoted to a brief discussion of potential future research topics and a review of the main findings derived from this study.

\section{$f(R)$ gravity and cosmology}
\label{s1}

In this section, we present a brief review of $f(R)$ gravity and its relevance to cosmological evolution. We then turn our attention 
to a specific $f(R)$ model that stands out as theoretically and 
observationally viable among the broader class of such 
theories, owing to its ability to satisfy essential consistency 
requirements. In the Jordan frame, the gravitational action 
governing $f(R)$ gravity takes the form~\cite{r55}:

\begin{equation}
\label{1}
S = \int \left( \frac{\sqrt{-g} \, f(R)}{16\pi G} \right) d^4x 
+ S_m + S_r ,   
\end{equation}

where $R$ denotes the Ricci scalar and $G$ is Newton's gravitational 
constant. The contributions from the matter and radiation sectors 
are encoded in $S_m$ and $S_r$, respectively. Throughout this work, 
we restrict ourselves to purely gravitational interactions between 
these two sectors, neglecting any direct coupling between them, so 
that each sector is independently conserved. Within the metric 
formulation, variation of the action~\eqref{1} with respect to the 
metric $g_{\mu\nu}$ yields the corresponding modified field equations:

\begin{eqnarray}
\label{2}
F G_{\mu\nu}
= -\frac{1}{2} g_{\mu \nu} \left( FR - f \right)
+ \nabla_{\mu}\nabla_{\nu}F - g_{\mu \nu} \Box F 
+ 8\pi G \left[T^{(\rm m)}_{\mu \nu} 
+ T^{(\rm r)}_{\mu \nu}\right],
\label{gravitational-eqns}
\end{eqnarray}

where $G_{\mu\nu} = R_{\mu\nu} - \left(1/2\right)g_{\mu\nu}R$ is 
the Einstein tensor; $\nabla_{\mu}$ denotes the covariant derivative; 
$\Box \equiv g^{\mu\nu}\nabla_{\mu}\nabla_{\nu}$; and 
$F \equiv f_{,R} = df(R)/dR$ (with $f_{,RR}$ denoting 
$d^2f(R)/dR^2$). The quantities $T^{(\rm m)}_{\mu\nu}$ and 
$T^{(\rm r)}_{\mu\nu}$ stand for the energy-momentum tensors of 
the matter and radiation sectors, respectively. It is worth noting 
that setting $f(R) = R$ in Eq.~\eqref{1} reduces the action to 
the standard Einstein--Hilbert form of General Relativity.

We now turn to the cosmological evolution within $f(R)$ gravity. 
Following the standard approach, we work in the homogeneous and 
isotropic background described by the 
Friedmann--Lema\^{i}tre--Robertson--Walker (FLRW) line element:

\begin{eqnarray}
\text{d}s^2 = -\text{d}t^2 + a^2(t)\left[\frac{\text{d}r^2}{1-kr^2}
+ r^2\left(\text{d}\theta^2 + \sin^2\theta\,\text{d}\phi^2
\right)\right],
\label{flrw}
\end{eqnarray}



The comoving coordinates are denoted by $(t, r, \theta, \phi)$, $a(t)$ is the cosmic scale factor, and $k$ denotes the spatial curvature, with $k=0$, $+1$, and $-1$ corresponding to a spatially flat, closed, and open universe, respectively. In this work we consider the spatially flat case, $k=0$, motivated by Planck satellite measurements of the cosmic microwave background, which constrain the spatial curvature to be very close to zero, $\Omega_k < 0.01$; the flat-universe assumption is therefore well justified for the present analysis.

Now if we use the metric and put it into the field equations~\eqref{2} we get the modified Friedmann equations:

\begin{eqnarray}
\label{4}
FH^2 = \frac{8\pi G}{3}\left(\rho_\text{m} + \rho_\text{r}\right) 
+ \frac{1}{6}\left(FR - f\right) - H\dot{F},
\label{FE-1} \\
\label{5}
F\dot{H} = -4\pi G\left(\rho_\text{m} + p_\text{m} 
+ \rho_\text{r} + p_\text{r}\right) 
- \frac{\ddot{F}}{2} + \frac{H\dot{F}}{2},
\label{FE-2}
\end{eqnarray}

where $H \equiv \dot{a}(t)/a(t)$ is the Hubble parameter, with 
an overdot denoting differentiation with respect to cosmic time. 
The matter and radiation components are modelled as perfect fluids, 
characterized by energy densities $\rho_\text{m}$ and 
$\rho_\text{r}$ and pressures $p_\text{m}$ and $p_\text{r}$, 
respectively. For the spatially flat FLRW background, the Ricci 
scalar takes the form:

\begin{eqnarray}
\label{6}
R = 12H^2 + 6\dot{H}.
\label{ricci}
\end{eqnarray}

It is instructive to recast the governing 
equations~\eqref{FE-1} and~\eqref{FE-2} in the form of effective 
Friedmann equations, namely $H^2 = \frac{8\pi G}{3}
\left(\rho_m + \rho_r + \rho_{\rm eff}\right)$ and 
$\dot{H} = -4\pi G\left(\rho_m + p_m + \rho_r + p_r 
+ \rho_{\rm eff} + p_{\rm eff}\right)$, where the effective 
energy density $\rho_{\rm eff}$ and effective pressure 
$p_{\rm eff}$ arising from the geometric modifications are 
given by:

\begin{eqnarray}
\label{7}
\rho_{\rm eff} \equiv \frac{(FR - f)}{16\pi G} 
- \frac{3H\dot{F}}{8\pi G} 
+ \frac{3}{8\pi G}\left(1 - F\right)H^2,
\label{rho-eff} \\
\label{8}
p_{\rm eff} \equiv -\frac{(FR - f)}{16\pi G} 
- \frac{\left(1 - F\right)\left(2\dot{H} + 3H^2\right)}{8\pi G} 
+ \frac{\ddot{F}}{8\pi G} + \frac{H\dot{F}}{4\pi G}.
\label{p-eff}
\end{eqnarray}

These geometric contributions effectively mimic a dark energy 
component embedded within the gravitational sector. The associated 
effective equation-of-state parameter, defined as 
$w_{\rm eff} \equiv p_{\rm eff}/\rho_{\rm eff}$, can be 
expressed as:

\begin{eqnarray}
\label{9}
w_{\rm eff} = -1 - \frac{H\dot{F} + 2\dot{H} 
- 2F\dot{H} - \ddot{F}}{3\left(1 - F\right)H^2 
- 3H\dot{F} + \frac{1}{2}\left(FR - f\right)}.
\label{w-eff}
\end{eqnarray}

This expression captures the departure from the cosmological 
constant behaviour $w_\Lambda = -1$ induced by modifications 
to the gravitational theory. For any given $f(R)$ model, one 
may therefore evaluate $w_{\rm eff}$ and quantify how far the 
model deviates from a pure $\Lambda$CDM scenario. One can 
readily verify that the definitions of $\rho_{\rm eff}$ and 
$p_{\rm eff}$ in Eqs.~\eqref{rho-eff} and~\eqref{p-eff} are 
consistent with the standard continuity equation:

\begin{eqnarray}
\label{10}
\dot{\rho}_{\rm eff} + 3\left(\rho_{\rm eff} 
+ p_{\rm eff}\right)H = 0.
\label{eff}
\end{eqnarray}

The system of equations is closed by the conservation equations 
governing the evolution of the matter and radiation fluids:

\begin{eqnarray}
\label{11}
\dot{\rho}_\text{m} + 3H\left(w_\text{m} + 1\right)
\rho_\text{m} = 0,
\label{balance-matter} \\
\label{12}
\dot{\rho}_\text{r} + 3H\left(w_\text{r} + 1\right)
\rho_\text{r} = 0,
\label{balance-radiation}
\end{eqnarray}

where $w_\text{m} = p_\text{m}/\rho_\text{m}$ and 
$w_\text{r} = p_\text{r}/\rho_\text{r}$ are the equation-of-state 
parameters for matter and radiation, respectively. Adopting the 
standard assignments $w_\text{m} = 0$ (pressureless dust) and 
$w_\text{r} = 1/3$ (relativistic radiation), 
Eqs.~\eqref{balance-matter} and~\eqref{balance-radiation} 
immediately yield the familiar scaling relations 
$\rho_\text{m} \propto a^{-3}$ and 
$\rho_\text{r} \propto a^{-4}$.

For any viable $f(R)$ model, a set of fundamental theoretical 
requirements must be satisfied. These include the positivity of 
the effective gravitational constant and the stability of 
cosmological perturbations. Specifically, the following 
conditions are required:

\begin{eqnarray}
\label{13}
f_{,R} > 0 \quad \text{and} \quad f_{,RR} > 0 \quad 
\text{for} \quad R \geq R_0 > 0,
\end{eqnarray}

where $R_0$ denotes the present-day value of the Ricci scalar. 
The condition $f_{,R} > 0$ ensures the absence of ghost 
instabilities, while $f_{,RR} > 0$ is necessary to avoid 
tachyonic instability~\cite{r77}. Beyond these theoretical 
requirements, any proposed $f(R)$ model must also be consistent 
with observational constraints. In the high-curvature regime, the model is required to asymptotically approach the 
$\Lambda$CDM limit:

\begin{eqnarray}
\label{14}
f(R) \rightarrow R - 2\Lambda, \quad \text{for} \quad 
R \geq R_0,
\end{eqnarray}

So as to faithfully reproduce the matter-dominated epoch and 
remain compatible with the equivalence principle as well as 
local gravitational tests. Furthermore, in order to guarantee 
the existence and stability of a late-time de Sitter solution, 
the following condition must hold:

\begin{eqnarray}
\label{15}
0 < \left(\frac{R\, f_{,RR}}{f_{,R}}\right)_{r} < 1 
\quad \text{at} \quad r = -\frac{R\, f_{,R}}{f} = -2.
\end{eqnarray}

Taking all of the above conditions into account, the class of 
physically viable $f(R)$ models admitting at most two free 
parameters can be expressed in the following general form:

\begin{eqnarray}
\label{16}
f(R) = R - 2\, y(R, b)\, \Lambda,
\label{e16}
\end{eqnarray}

where the function $y(R, b)$ encodes the deviation of the 
$f(R)$ modification from  general relativity with a cosmological constant (GR$+\Lambda$), and the dimensionless distortion parameter $b$ quantifies the 
degree of this departure. Within this framework, the present 
study focuses on a specific representative of this class, 
namely the Starobinsky $f(R)$ model~\cite{r78,r106}.\\

\textbf{The Starobinsky $f(R)$ model:}
 The Starobinsky $f(R)$ gravity model~\cite{r78,r106}, in which the gravitational action is modified according to:

\begin{eqnarray}
f(R) = R - \lambda R_{\mathrm{S}} \left[1 - 
\left(1 + \frac{R^2}{R_{\mathrm{S}}^2}\right)^{-n}
\right],
\label{StarfR}
\end{eqnarray}

where $R_{\mathrm{S}}$ is a characteristic curvature 
scale associated with the observed dark energy density, 
$\lambda > 0$ is a dimensionless amplitude parameter, 
and $n > 0$ controls the steepness of the deviation 
from $\Lambda$CDM. Both $\lambda$ and $R_{\mathrm{S}}$ 
can, in principle, be constrained through measured 
cosmological parameters. Equation~\eqref{StarfR} 
can be brought into correspondence with the general 
form of Eq.~\eqref{e16}, in which case the distortion 
function $y(R, b)$ takes the explicit form:

\begin{equation}
\label{18}
y(R, b) = 1 - \frac{1}{\left[1 + 
\left(\dfrac{R}{\Lambda\, b}\right)^2
\right]^n},
\end{equation}

where the correspondence with the original model 
parameters is established via $\Lambda = \lambda 
R_{\mathrm{S}}/2$ and $b = 2/\lambda$. Throughout 
this work, we fix $n = 1$, as this parameter is 
entirely statistically degenerate with the remaining 
free parameters and thus cannot be independently 
determined from the data. In the limiting 
case $b \rightarrow 0$ (equivalently, 
$\lambda \rightarrow \infty$) with 
$R_{\mathrm{S}} \rightarrow 0$ subject to 
$\lambda R_{\mathrm{S}} \rightarrow 2\Lambda$, 
The Starobinsky model asymptotically reduces to 
the $\Lambda$CDM limit, recovering 
$f(R) \rightarrow R - 2\Lambda$. The free parameter $b$ thus serves as a measure of the degree of departure from  GR$+\Lambda$ (the $\Lambda$CDM background), with $b=0$ corresponding to $f(R)=R-2\Lambda$. Since $\lambda > 0$ by construction and $b = 2/\lambda$, the physically admissible domain of the distortion parameter is restricted to $b \geq 0$; negative values of $b$ do not correspond to a distinct branch of the model, as Eqs.~\eqref{18} and \eqref{Hz} depend on $b$ only through $b^2$ and $b^4$, and are therefore statistically and physically identical for $b$ and $-b$. We accordingly restrict the MCMC prior on $b$ to the physical domain $b \geq 0$ throughout this work.\\

 \par\emph{Viability domain of $b$}. The condition $b\geq0$ is necessary but not sufficient, because a viable model must also satisfy Eqs.~\eqref{13}--\eqref{15}. For $n=1$ and $x\equiv R/R_S$ one has $f_{,R}=1-2\lambda x/(1+x^2)^2$ and $f_{,RR}=2\lambda(3x^2-1)/[R_S(1+x^2)^3]$, so that $f_{,RR}>0$ for $x>1/\sqrt3$. The de Sitter condition $Rf_{,R}=2f$ gives
\begin{equation}
\lambda=\frac{(1+x_{\rm dS}^2)^2}{2\,x_{\rm dS}^3},
\label{lamdS}
\end{equation}
which has a minimum $\lambda_{\min}=8/(3\sqrt3)$ at $x_{\rm dS}=\sqrt3$. At the de Sitter point, $f_{,R}=1-x_{\rm dS}^{-2}$ and $Rf_{,RR}/f_{,R}=(3x_{\rm dS}^2-1)/(x_{\rm dS}^4-1)$, which lies in $(0,1)$ if and only if $x_{\rm dS}>\sqrt3$, i.e.\ on the stable branch of Eq.~\eqref{lamdS}. A stable de Sitter point therefore exists only for $\lambda>8/(3\sqrt3)$, that is
\begin{equation}
0<b=\frac{2}{\lambda}<\frac{3\sqrt3}{4}\simeq1.299,
\label{bvia}
\end{equation}
and for $b>3\sqrt3/4$ there is no de Sitter point at all. We checked this with the exact background of Sec.~\ref{s2} (for $\Omega_m=0.31$): for $b<3\sqrt3/4$ the solution satisfies $f_{,R}>0$ and $f_{,RR}>0$ from $z\simeq6$ to the far future and approaches the stable de Sitter point, e.g.\ $R/R_S\to7.74$, $3.38$, $2.19$ for $b=0.5$, $1.0$, $1.25$, in agreement with Eq.~\eqref{lamdS}; for $b=1.35$, $1.5$, $1.8$ instead, $R/R_S$ decreases to $1/\sqrt3$, where $f_{,RR}=0$ and the background equations become singular, at $\ln a\simeq7.8$, $3.5$ and $1.8$. We therefore take $0\leq b<3\sqrt3/4$ as the physically viable domain, and use it as the prior domain for the sampling and for the evidence.\\

 For this model, an analytic approximation for the expansion rate $H(z)$ can be derived. This analytical expression was previously obtained by one of the authors in \cite{r77}, and is given by

\begin{eqnarray}
\frac{H(z)^2}{H_0^2} &=& 1 - \Omega_m + (1+z)^3\Omega_m 
\nonumber\\
&+& \frac{b^2\left(-1+\Omega_m\right)^3 
\left[32\left(-1+\Omega_m\right)^2 
+ 32(1+z)^3\left(-1+\Omega_m\right)\Omega_m 
- 37(1+z)^6\Omega_m^2\right]}
{(1+z)^{12}\left(-\dfrac{4(-1+\Omega_m)}{(1+z)^3} 
+ \Omega_m\right)^4} \nonumber\\
&+& \frac{b^4\left(-1+\Omega_m\right)^5}
{(1+z)^{30}\left(-\dfrac{4(-1+\Omega_m)}{(1+z)^3} 
+ \Omega_m\right)^{10}} \nonumber\\
&\times& \Big[20480\left(-1+\Omega_m\right)^6 
+ 63488(1+z)^3\left(-1+\Omega_m\right)^5\Omega_m 
\nonumber\\
&-& 234880(1+z)^6\left(-1+\Omega_m\right)^4\Omega_m^2 
+ 289024(1+z)^9\left(-1+\Omega_m\right)^3\Omega_m^3 
\nonumber\\
&-& 44552(1+z)^{12}\left(-1+\Omega_m\right)^2\Omega_m^4 
- 82748(1+z)^{15}\left(-1+\Omega_m\right)\Omega_m^5 
\nonumber\\
&+& 123(1+z)^{18}\Omega_m^6\Big].
\label{Hz}
\end{eqnarray}

Equation~\eqref{Hz} is obtained in Ref.~\cite{r77} as a perturbative solution of the trace of the modified field equations, expanded to $\mathcal{O}(b^4)$ in the distortion parameter $b$; matter and the cosmological constant are the only sources retained in this expression, consistent with its use in Ref.~\cite{r77}. Because the expansion is truncated at $b^4$, its accuracy degrades as $b$ increases. We therefore do \emph{not} use Eq.~\eqref{Hz} in the likelihood: all constraints in this paper are obtained with the exact numerical solution of Eqs.~\eqref{4}--\eqref{5} described in Sec.~\ref{s2}, and Eq.~\eqref{Hz} is retained only as an analytic approximation whose accuracy as a function of $b$ is quantified in Sec.~\ref{s3} and Appendix~II.

\section{Datasets and Methodology}
\label{s2}

\subsection{Cosmic Chronometer}
The Cosmic Chronometer (CC) method offers a direct means of examining the universe's expanding history. This approach, which was first put out in Ref.~\cite{r79}, uses the differential age development of passively developing early-type galaxies to estimate the Hubble parameter. The Hubble parameter in a Friedmann–Robertson–Walker (FRW) universe may be expressed as $H(z) = -\frac{1}{1+z}\frac{dz}{dt},$ demonstrating that a measurement of the number $dz/dt$ enables a direct calculation of $H(z)$. CC observations are very helpful for limiting cosmological models since this method does not rely on an integrated distance relation. Ref.~\cite{r80} provides a thorough explanation of the CC approach, including how observational errors and potential systematic effects are handled. We employ a compilation of $H(z)$ data from the CC approach as published in Refs.~\cite{r80,r81} for the current analysis. The data set comprises 33 Hubble parameter observations in the redshift range $0 < z < 2$, which corresponds to about 10 Gyr of cosmic history \cite{r80, r81, r82, r83, r84}. No external local $H_0$ prior is imposed in addition to these 33 $H(z)$ measurements in any of the dataset combinations analyzed in this work.

\subsection{\textbf{DESI BAO DR-2}}
We use measurements of baryon acoustic oscillation (BAO) from the Dark Energy Spectroscopic Instrument (DESI–DR2) second data release, which includes Lyman-$\alpha$ forest tracers~\cite{r86} and observations of galaxies and quasars~\cite{r87}. Both isotropic and anisotropic limits covering the redshift range $0.295 \leq z \leq 2.330$, divided into nine redshift bins, are provided by the BAO data, which are displayed in Table IV of Ref. \cite{r87}. The measurements are displayed in terms of the volume-averaged distance $D_V/r_d$, the Hubble distance $D_H/r_d$, and the transverse comoving distance $D_M/r_d$. The comoving sound horizon at the baryon drag epoch $r_d$ divides each of them. We include the correlation coefficients $r_{V,M/H}$ and $r_{M,H}$, which represent the correlations between $D_V/r_d$ and $D_M/D_H$ and between $D_M/r_d$ and $D_H/r_d$, respectively, in order to appropriately account for the statistical links between these variables. Throughout this study, this set of BAO measurements is referred to as the \emph{DR2} dataset.

\subsection{\textbf{Big Bang Nucleosynthesis}}
 We use Big Bang Nucleosynthesis (BBN) constraints in our study, which are derived from measurements of the primordial abundances of light elements. Specifically, we take into account the observational determination of the deuterium abundance, represented as $y_{DP} = 10^{5} n_{D}/n_{H}$ \cite{r88}, and the helium mass fraction, $Y_{P}$ \cite{r89}. The BBN probability depends on the effective number of relativistic neutrino species $N_{\rm eff}$ and primarily constrains the physical baryon density $\omega_{b} \equiv \Omega_{b}h^{2}$. We use the conventional value $N_{\rm eff} = 3.046$ in this study. The PArthENoPE~2.0 code \cite{r90} is used to calculate the theoretical predictions for the primordial element abundances.

 \subsection{Type Ia Supernovae (SN Ia)}

In this analysis, we utilize several recent compilations of Type Ia supernova (SN Ia) observations, described as follows:

\begin{enumerate}
    \item \textbf{PantheonPlus and PantheonPlus+SH0ES:} 
    
    Distance modulus data from 1701 light-curve observations belonging to 1550 different SN Ia events are available in the PantheonPlus collection, which covers the redshift range $0.01 \leq z \leq 2.26$ \cite{r91}. We refer to this dataset as \emph{PP} throughout this study.

In order to directly calculate the absolute magnitude of SN Ia, we also examine a calibrated version of this compilation that includes the most recent SH0ES Cepheid host-galaxy distance anchoring \cite{r19}. By calibrating the supernova luminosities using Cepheid distances, this methodology provides a more robust framework for cosmological inference than methods that impose a prior on $H_0$ from SH0ES data. The dataset is known as \emph{PPS}.

\textbf{Union 3.0:}

2087 SN Ia spread over the redshift range $0.001 < z < 2.260$ \cite{r92} make up the Union 3.0 collection. The PantheonPlus sample overlaps with 1363 of these supernovae. Union 3.0's methodical handling of observational uncertainty using a Bayesian hierarchical modeling methodology is one of its main features. This dataset is designated as \emph{Union3} in the analysis that follows. In the likelihood we use the public binned version of the compilation: $22$ distance moduli in the redshift range $0.05\leq z\leq2.262$ with their full covariance matrix, so that the Union3 likelihood contains $22$ supernova data points.

\item \textbf{DESY5:}

A newly generated and homogeneously chosen sample of 1635 photometrically categorized SN Ia covering the redshift range $0.1 < z < 1.3$ \cite{r93} is included in the Dark Energy Survey (DES) Year 5 data release. 194 low-redshift SN Ia in the range $0.025 < z < 0.1$ that overlap with the PantheonPlus sample are included to this compilation. This dataset is called \emph{DESY5}.
\end{enumerate}

The Boltzmann solver \texttt{CLASS}~\cite{r94,r95} is used to assess all cosmological observables. We interface \texttt{CLASS} with the Markov Chain Monte Carlo sampler \texttt{MontePython}~\cite{r96}, which has been suitably adjusted to accommodate the $f(R)$ gravity situations explored in this study, in order to get observational constraints on the models under investigation. Following the physical viability requirement $\lambda>0$ discussed in Sec.~\ref{s1} (equivalently $b\geq0$), the prior on the distortion parameter $b$ is restricted to the physical domain $b \geq 0$ and, in addition, to the viability limit $b<3\sqrt3/4$ of Sec.~\ref{s1} in all MCMC runs reported below, rather than allowing $b$ to range over both signs.  \emph{Exact background.} The background expansion is obtained by solving the field equations~\eqref{4}--\eqref{5} numerically for the Starobinsky model with $n=1$, without any expansion in $b$; the truncated expression, Eq.~\eqref{Hz}, is not used in the analysis. With $N=\ln a$, $E^2(N)\equiv H^2/H_0^2$, primes denoting $d/dN$, and all quantities in units of $H_0$, one has $R=12E^2+3E^{2\prime}$, and Eq.~\eqref{4} becomes a second-order equation,
\begin{equation}
E^{2\prime\prime}=\frac13\left[\frac{S}{E^{2}\,f_{,RR}}-12\,E^{2\prime}\right],\qquad 
S\equiv\frac{(F-1)R}{6}+\frac{\Lambda\,y(R,b)}{3}+\Omega_m e^{-3N}-F\,E^2,
\label{ode}
\end{equation}
with $x\equiv R/(\Lambda b)$, $y(R,b)=1-(1+x^2)^{-1}$ (Eq.~\eqref{18} for $n=1$), $F=1-4R/[\Lambda b^2(1+x^2)^2]$ and $f_{,RR}=-\frac{4}{\Lambda b^2}\left[(1+x^2)^{-2}-4x^2(1+x^2)^{-3}\right]$. We integrate Eq.~\eqref{ode} with an implicit Radau method (relative tolerance $10^{-9}$) from $N_i=-2$ ($z\simeq6.4$), with initial conditions $E^2=\Omega_m e^{-3N}+\Lambda/3$ and $E^{2\prime}=-3\Omega_m e^{-3N}$, and fix $\Lambda/H_0^2$ by a shooting method such that $E^2(N=0)=1$ (to $10^{-11}$). Changing $N_i$ from $-2$ to $-3$ changes $E^2(0)$ by only $6\times10^{-8}$. For all  $b$ in the viable domain $b<3\sqrt3/4$ that we checked, the solution satisfies $f_{,R}>0$ and $f_{,RR}>0$ for $-2\leq N\leq0$, so the viability conditions of Eq.~\eqref{13} hold.

To use this solution inside the MCMC, the deviation from the matter-plus-$\Lambda$ expansion, $\delta E^2(N;\Omega_m,b)\equiv E^2_{\rm exact}-[\Omega_m e^{-3N}+1-\Omega_m]$, is pre-computed on a regular grid ($\Omega_m\equiv\Omega_b+\Omega_{cdm}\in[0.24,0.40]$ in steps of $0.02$, $b\in[0,1.8]$ in steps of $0.2$, and $161$ nodes in $N\in[-2,0]$) and interpolated with cubic (Catmull--Rom) interpolation in all three variables. In the modified \texttt{CLASS} background module the Hubble rate is then $H^2=\rho_{\rm tot}^{\texttt{CLASS}}+H_0^2\,\delta E^2$, where $\rho_{\rm tot}^{\texttt{CLASS}}$ is the full, standard multi-species density computed by \texttt{CLASS} (photons, baryons, cold dark matter, massless/massive neutrinos and $\Lambda$). Since $\delta E^2(N=0)=0$, the input $H_0$ is exactly the present-day Hubble rate. For $z>6.4$, $\delta E^2$ is held at its $N=-2$ value, which is below $10^{-3}$ of the total density at $z=6.4$ and negligible at earlier times. The interpolation error is below $4.1\times10^{-5}$ in $E^2$ at off-grid test points, including the posterior means of Table~\ref{t1}. Parameter points outside the grid are rejected, which implies bounds $0.24\leq\Omega_m\leq0.40$ and $b\leq1.8$; the $\Omega_m$ posteriors ($\simeq0.31\pm0.008$) lie well inside, and the bound $b\leq1.8$ of the table lies above the viability limit $b<3\sqrt3/4$ of Sec.~\ref{s1}, which is the bound actually imposed on the chains (Sec.~\ref{s2}.E); the part of the table with $b>3\sqrt3/4$ is not used.

 Radiation and the massive neutrino enter through the total density computed by \texttt{CLASS}, to which the $f(R)$ correction $\delta E^2$ is added. Since $\delta E^2$ was derived from Eq.~\eqref{ode} with matter and $\Lambda$ only, this superposition is an approximation, which we have quantified by solving Eq.~\eqref{ode} with radiation ($\Omega_r=9.05\times10^{-5}$) and with a matter density that includes the massive neutrino ($\Omega_\nu=1.4\times10^{-3}$). The maximum relative difference in $E^2$ between this full solution and the superposition used in the analysis, over $0\leq z\leq6.3$, is $1.6\times10^{-5}$ (PPS), $1.7\times10^{-4}$ (PP) and $2.2\times10^{-4}$ (DESY5) at the posterior means, and $2.7\times10^{-4}$ at the upper end of the viable domain ($b=3\sqrt3/4$), i.e.\ far below the precision of the BAO and SN data. For $z>6.4$ the correction $\delta E^2$ is held constant; it is below $3\times10^{-4}$ of the total density at $z=6.4$ for all $b$ in the viable domain, and, the total density growing as $(1+z)^3$, it is $\lesssim10^{-10}$ at the baryon drag epoch and smaller still at BBN. The BBN predictions and the sound horizon $r_d$ are therefore unaffected by the $f(R)$ correction at this level, and are computed by \texttt{CLASS} with the full radiation and neutrino sector.

\subsection{Reproducibility and statistical methodology}

For reproducibility, we summarize here the complete statistical setup used to obtain the results of this work.

\emph{Sampled parameters and priors.} The MCMC parameter vector consists of the baryon density $\omega_b\equiv\Omega_bh^2$, the cold dark matter density $\omega_{cdm}\equiv\Omega_{cdm}h^2$, the Hubble constant $H_0$, the Starobinsky distortion parameter $b$, and the SN~Ia absolute magnitude nuisance parameter $M$; all priors are flat. The prior ranges \emph{implemented in the \texttt{MontePython} runs} were: $\omega_b$ and $M$ unbounded; $\omega_{cdm}\geq0$ with no upper limit; $40\leq H_0\leq80$ km s$^{-1}$ Mpc$^{-1}$; and, for the distortion parameter, $0\leq b\leq1.299$, i.e.\ the viability limit $b<3\sqrt3/4\simeq1.29904$ of Eq.~\eqref{bvia}, imposed as a hard prior range in the runs. The pre-computed table of Sec.~\ref{s2} extends to $b=1.8$ and to $\Omega_m\equiv(\omega_b+\omega_{cdm})/h^2\in[0.24,0.40]$, and parameter points outside it are rejected; the $\Omega_m$ range contains the whole posterior to many $\sigma$ and does not affect the results. All constraints, figures and statistics reported in this paper, and the evidence, refer to these runs. For comparison, in preliminary runs with the broader prior $0\leq b\leq1.8$ the fraction of the posterior mass at $b\geq3\sqrt3/4$ was $34\%$ (PP), $0.1\%$ (PPS), $57\%$ (Union3) and $80\%$ (DESY5), and the Bayes factors obtained by restricting those chains to the viable domain, $\ln B=+2.02$, $-1.07$, $+2.54$, $+6.54$, agree with those of the final runs (Table~\ref{t2}) to within $0.07$. The $\Lambda$CDM runs use the same priors on $\omega_b$, $\omega_{cdm}$, $H_0$ and $M$ and have no parameter $b$.

\emph{Proper priors for the Bayesian evidence.} The evidence requires normalized priors, which the unbounded priors on $\omega_b$ and $M$ are not. For the evidence we therefore define finite flat priors, identical in the Starobinsky and $\Lambda$CDM models: $\omega_b\in[0.010,0.040]$, $\omega_{cdm}\in[0.05,0.25]$, $H_0\in[40,80]$ km s$^{-1}$ Mpc$^{-1}$, $M\in[-21,-18]$, and, for the Starobinsky model only, $b\in[0,3\sqrt3/4]$. In every case these boxes contain the entire posterior mass. Since the likelihood is negligible outside the boxes, the evidence of each model is $Z=Z_{\rm unit}/V$, with $Z_{\rm unit}\equiv\int\mathcal{L}\,d\theta$ and $V$ the prior volume. The volume of the box in $(\omega_b,\omega_{cdm},H_0,M)$ is the same for both models and cancels in the Bayes factor, which then depends only on the prior volume of $b$:
\begin{equation}
\ln B=\ln Z_{\rm Star}-\ln Z_{\Lambda{\rm CDM}}=\ln Z^{\rm unit}_{\rm Star}-\ln Z^{\rm unit}_{\Lambda{\rm CDM}}-\ln(b_{\max}-b_{\min}),\quad b_{\min}=0,\;b_{\max}=3\sqrt3/4\simeq1.299 .
\label{lnBprior}
\end{equation}
The widths of the boxes of $\omega_b$, $\omega_{cdm}$, $H_0$ and $M$ do not affect $\ln B$ as long as they are common to the two models.

\emph{Nuisance/calibration parameters.} A single nuisance parameter, the SN~Ia absolute magnitude $M$, is sampled for each SN combination; the covariance matrix for each SN compilation (PP, PPS, Union3, DESY5) is taken directly from the corresponding public data release and already incorporates the calibration/systematic covariance provided by each SN team.

\emph{Likelihood modules.} We use the public \texttt{MontePython} likelihoods \texttt{bao\_desi\_DR2}\footnote{DESI-DR2 BAO likelihood and covariance: \url{https://github.com/LauraHerold/MontePython_desilike/blob/main/likelihood/bao_desi_all/}} (DESI-DR2 BAO), \texttt{bbn\_prior}\footnote{BBN likelihood, distributed with the public \texttt{MontePython} repository: \url{https://github.com/brinckmann/montepython_public/tree/3.6/montepython/likelihoods}} (BBN, with $N_{\rm eff}=3.046$ as in Sec.~III.C), \texttt{cosmic\_clocks\_2016}\footnote{CC $H(z)$ data compilation: \url{https://github.com/AhmadMehrabi/Cosmic_chronometer_data}} (33 CC $H(z)$ measurements, with no additional $H_0$ prior; see Sec.~III.A), and, for the SN sector, one of \texttt{PantheonPlus}, \texttt{PantheonPlusSH0ES}\footnote{PantheonPlus and PantheonPlusSH0ES likelihoods and covariance matrices, distributed with the public \texttt{MontePython} repository: \url{https://github.com/brinckmann/montepython_public/tree/3.6/montepython/likelihoods}}, \texttt{Union3}, or \texttt{DESY5}\footnote{Union3 and DESY5 distance-modulus data and covariance matrices: \url{https://github.com/CobayaSampler/sn_data}} depending on the dataset combination.

\emph{Local $H_0$ likelihood.} As clarified in Sec.~III.A, no external local $H_0$ prior is imposed in any of the four dataset combinations.

\emph{Radiation and neutrino sector.} We adopt the standard \texttt{CLASS} default settings for the radiation and neutrino sector ($N_{\rm ur}=2.0328$, one massive neutrino species with $N_{\rm ncdm}=1$ and $m_{\rm ncdm}=0.06$~eV), giving an effective number of relativistic species $N_{\rm eff}\simeq3.044$, consistent with the value $N_{\rm eff}=3.046$ adopted for the BBN likelihood (Sec.~III.C); no other cosmological parameters are fixed away from their standard \texttt{CLASS} default values.  Throughout the paper $\Omega_m\equiv\Omega_b+\Omega_{cdm}=(\omega_b+\omega_{cdm})/h^2$, i.e.\ the massive neutrino, whose present density parameter is $\Omega_\nu\simeq m_\nu/(93.14\,h^2\,{\rm eV})\simeq1.4\times10^{-3}$, is not included in $\Omega_m$ (it is included in the total density computed by \texttt{CLASS}); this is the $\Omega_m$ used in the exact background of Sec.~\ref{s2}, in Eq.~\eqref{lnBprior} and in Tables~\ref{t1}--\ref{t2}.

\emph{Convergence.} All four chains were run until the Gelman-Rubin convergence criterion $R-1<0.01$ was achieved for every sampled parameter. For the final Starobinsky chains (four chains for each dataset combination, after removing $30\%$ of each chain as burn-in) the largest value of $R-1$ over the sampled parameters $\omega_b$, $\omega_{cdm}$, $H_0$, $b$ and $M$ is $0.0008$ (PP), $0.0006$ (PPS), $0.0005$ (Union3) and $0.0004$ (DESY5).

\emph{Code availability.} All computations use the publicly available \texttt{CLASS} Boltzmann code\footnote{\url{https://github.com/lesgourg/class_public}} and the \texttt{MontePython} sampler\footnote{\url{https://github.com/brinckmann/montepython_public}}. The modification to the \texttt{CLASS} background module (file \texttt{background.c}) consists of the table look-up described in Sec.~\ref{s2}, which is used instead of the closed-form approximation Eq.~\eqref{Hz}. The table $\delta E^2$ is generated from Eq.~\eqref{ode} by a short \texttt{Python} script (\texttt{SciPy} Radau integrator plus shooting). The \texttt{CLASS} and \texttt{MontePython} codes and all observational data sets are publicly available (links above and in Data availability). The material generated in this work is archived in a versioned release with a permanent DOI (Zenodo), \url{https://doi.org/10.5281/zenodo.24720598}: (i) the modified \texttt{CLASS} background module (\texttt{background.c}); (ii) the background grid (the table $\delta E^2$) and the script that generates it; (iii) the routines that compute $q_0$, $j_0$ and $s_0$ from the exact derivatives of Eq.~\eqref{ode} (Sec.~IV, Appendix~III), including the $(\Omega_m,b)$ grid and its spline interpolation; (iv) the analysis configurations, i.e.\ the \texttt{MontePython} parameter files and priors, and the scripts for the interval and boundary statistics; and (v) the pre-computed $(\Omega_m,b)$ grid of $q_0$, $j_0$, $s_0$ together with the scripts that turn any \texttt{MontePython} chain into the derived-parameter statistics, intervals and figures, as equivalent reproducibility material. The raw \texttt{MontePython} chains are not deposited because of their size; they are available from the corresponding author on reasonable request.

\section{Result and Discussion}
\label{s3}

\begin{figure}[hbt!]
    \centering
\includegraphics[width=0.9\linewidth]{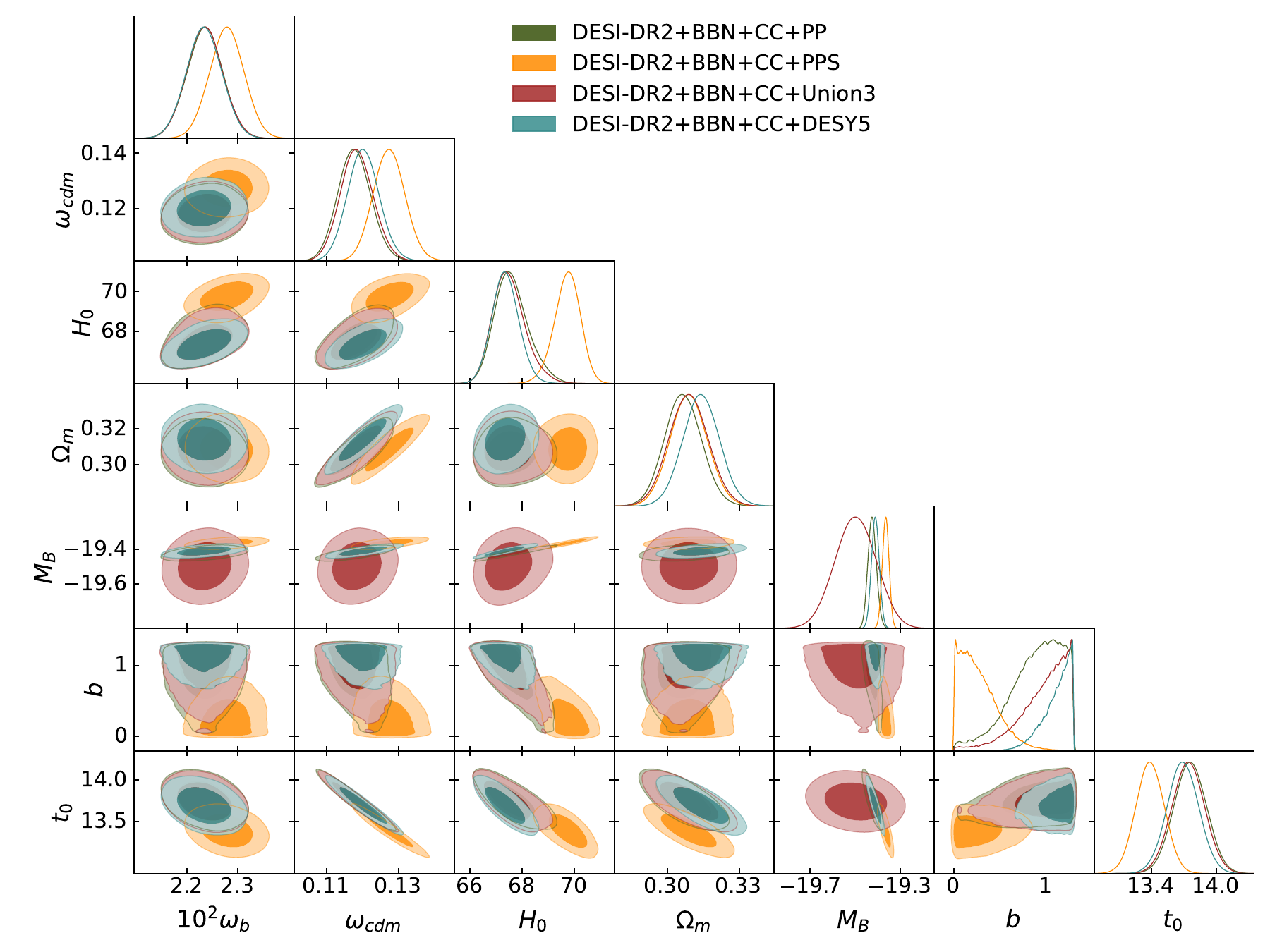}
    \caption{Two-dimensional marginalized posterior contours at 68\% and 95\% CL for the cosmological parameters  obtained from the Starobinsky $f(R)$ gravity model using four dataset combinations: 
    DESI-DR2+BBN+CC+PP, DESI-DR2+BBN+CC+PPS, DESI-DR2+BBN+CC+Union3, and DESI-DR2+BBN+CC+DESY5. The diagonal panels show the one-dimensional marginalized posterior distributions for each parameter.}
    \label{f1}
\end{figure}

\begin{figure}[hbt!]
    \centering
\includegraphics[width=0.45\linewidth]{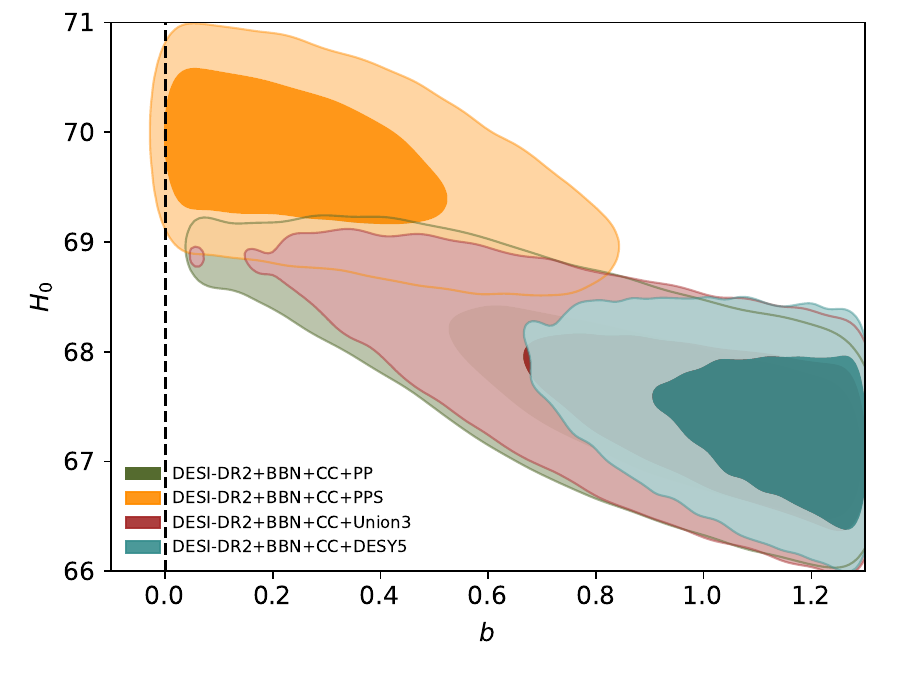}
    \caption{Two-dimensional marginalized posterior contours in the $(b-H_0)$ plane at 68\% and 95\% CL for the Starobinsky $f(R)$ gravity model using four dataset combinations: 
    DESI-DR2+BBN+CC+PP, DESI-DR2+BBN+CC+PPS, DESI-DR2+BBN+CC+Union3, and DESI-DR2+BBN+CC+DESY5.}
    \label{f2}
\end{figure}

The observational constraints on the Starobinsky $f(R)$ gravity model obtained 
from four dataset combinations are summarized in Table~\ref{t1}, and the 
corresponding marginalized posterior distributions are displayed in Figure~\ref{f1}. 
The Hubble constant $H_0$ shows a clear dataset dependence: the DR2+BBN+CC+PPS 
combination yields the highest value $H_0 =  69.73^{+0.53}_{-0.45}$ km s$^{-1}$ Mpc$^{-1}$, 
owing to the SH0ES Cepheid calibration~\cite{r19}, while the remaining combinations 
return lower values ($67.36$--$67.61$ km s$^{-1}$ Mpc$^{-1}$) broadly consistent with the Planck 2018 $\Lambda$CDM estimate~\cite{r21}, but lower by $1.8$--$2.3\sigma$ than the $\Lambda$CDM values obtained from the same data ($68.89$--$68.96$ km s$^{-1}$ Mpc$^{-1}$), indicating that the Starobinsky model does not fully resolve 
the $H_0$ tension on its own. The matter density parameter, $\Omega_m$, is well constrained in all the data combinations, with  DESY5 yielding a marginally higher value ($0.3140\pm0.0077$),  possibly related to differences in the treatment of systematics in this compilation~\cite{r93}. The absolute magnitude of the SNe Ia, $M_B$, follows the same trend: the value is least negative in PPS, agreeing with the SH0ES calibration~\cite{r37}, whereas others are in closer accord with the inverse distance ladder estimate~\cite{r38}. The distortion parameter $b$, which describes deviation from $\Lambda$CDM, is sampled over its  physically viable domain $0\leq b<3\sqrt3/4$ (see Sec.~\ref{s1}). The DR2+BBN+CC+PPS combination yields $b=0.278^{+0.075}_{-0.27}$, whose $68\%$ credible interval reaches the boundary $b=0$ (see below), whereas the PP, Union3, and DESY5 combinations yield $b=0.89^{+0.40}_{-0.12}$, $b=0.967^{+0.33}_{-0.086}$, and $b=1.11^{+0.19}_{-0.049}$, respectively, whose $68\%$ credible intervals do not reach the boundary $b=0$. For these three combinations the posteriors rise towards the viability limit $b=3\sqrt3/4\simeq1.299$ (Figs.~\ref{f1} and \ref{f2}): the upper $68\%$ limits ($0.89+0.40$, $0.967+0.33$ and $1.11+0.19$) coincide with it, and $13\%$, $20\%$ and $35\%$ of the posterior mass lies at $b>1.2$ (PP, Union3, DESY5). The data therefore do not close the posterior of $b$ inside the physically allowed domain, and the PP, Union3 and DESY5 constraints should be read as a preference for $b>0$ whose upper end is set by the viability condition, rather than as a measurement of $b$. The PPS combination remains consistent with the standard $\Lambda$CDM scenario.

\emph{Interval definitions and the boundary $b=0$.} All ranges quoted for the parameters of Table~\ref{t1} are posterior means with the minimal (shortest) $68\%$ credible intervals computed by \texttt{MontePython info}; they are not equal-tailed percentile intervals. Since $b\geq0$, the GR/$\Lambda$CDM limit $b=0$ lies on the boundary of the parameter space, and a continuous posterior assigns zero probability to the single point $b=0$. A statement about $b=0$ therefore requires either (i) saying whether a credible region reaches the boundary, or (ii) a test of the nested model $b=0$. We use both, together with the Bayes factors of Sec.~\ref{s3b}. (i) For PPS the shortest $68\%$ interval returned by \texttt{MontePython}, $[0.008,0.353]$, reaches the boundary (the posterior decreases monotonically from $b=0$) {only in a numerical sense: its lower end is not exactly zero because \texttt{MontePython} builds the interval from a binned (interpolated) histogram, and the posterior is nearly flat at small $b$ (its density decreases by only $\simeq6\%$ between the bins $0\leq b<0.05$ and $0.15\leq b<0.20$). Computed directly from the chain samples, the shortest $68\%$ interval is $[0.0001,0.3476]$, and the highest-density $68\%$ region obtained from histograms reflected at $b=0$ is $[0,0.35]$--$[0,0.36]$ for bin widths $0.01$--$0.05$. We therefore distinguish the numerical interval from the physical one-sided statement: $b<0.35$ is an integrated $68\%$ upper quantile, $P(b<0.3475)=0.683$ (and $b<0.69$ at $95\%$), which coincides with the highest-density limit within the binning, since the density decreases monotonically from $b=0$. We quote it as the one-sided upper limit $b<0.35$ at $68\%$ CL}; for PP, Union3 and DESY5 the $68\%$ intervals, $[0.77,1.29]$, $[0.88,1.30]$ and $[1.06,1.30]$, do not reach the boundary. (ii) Because the model depends on $b$ only through $b^2$ at small $b$ (Eq.~\eqref{Hz}), the natural parameter is $u=b^2\geq0$, for which the null value $u=0$ lies on the boundary of a regular one-parameter family. The likelihood-ratio statistic $\Delta\chi^2=\chi^2_{\min}(\Lambda{\rm CDM})-\chi^2_{\min}({\rm Star})$ is then asymptotically distributed as $\frac12\chi^2_0+\frac12\chi^2_1$ under the null~\cite{r102,r103}, so that the one-sided significance is $Z=\sqrt{\Delta\chi^2}$ and $p=\frac12{\rm erfc}\left(\sqrt{\Delta\chi^2/2}\right)$ {for $\Delta\chi^2>0$, while for $\Delta\chi^2=0$ the survival probability of the mixture is exactly $p=1$ (the value $1/2$ is only the limit $\Delta\chi^2\to0^+$)}. With the values of Table~\ref{t2} we find $\Delta\chi^2=5.28$, $0$ {(for PPS the reported $\Delta\chi^2_{\min}=+0.03$ has the wrong sign for a nested model and reflects the finite accuracy of the minimisation; we set $\Delta\chi^2=0$)}, $7.03$ and $16.47$, i.e.\ $Z=2.3\sigma$, $0$, $2.7\sigma$ and $4.1\sigma$ ($p=1.1\times10^{-2}$, {$1$}, $4.0\times10^{-3}$ and $2.5\times10^{-5}$) for PP, PPS, Union3 and DESY5. These numbers use the maximum of the likelihood inside the viable domain and the asymptotic distribution, so they are indicative. (iii) The Bayes factors of Sec.~\ref{s3b}, $2\ln B=4.2$, $-2.2$, $5.1$ and $13.1$ (prior-dependent, Table~\ref{t3}), give the same ordering. Taken together, there is no evidence for a departure from $\Lambda$CDM for PPS, weak evidence for PP and Union3, and clear evidence only for DESY5; the expression ``preference for $b>0$'' used below must be read in this sense, and not as the exclusion of the single point $b=0$.
 The physical baryon density, $\omega_b$, shows consistency for all combinations and agrees with standard BBN expectations~\cite{r90}, whereas $\omega_{cdm}$ shows a clear change in the case of PPS, owing to the degeneracy between $H_0$ and $\omega_{cdm}$, evident from Figure~\ref{f1}. The best-fit values of $\chi^2$ alone are not sufficient to establish whether the Starobinsky model is favoured over $\Lambda$CDM, since the additional free parameter $b$ is expected to produce a modest reduction in $\chi^2_{\min}$ even if it is not required by the data; a dedicated comparison using AIC, BIC, and the Bayesian evidence is presented in Sec.~\ref{s3b}. The inferred age of the universe $t_0$ ranges from $13.39 \pm 0.13$ to 
 $13.76 \pm 0.15$ Gyr across the four dataset combinations, consistent 
with independent age estimates from globular clusters~\cite{r35} and 
the Planck 2018 result under $\Lambda$CDM~\cite{r21}. The PPS combination 
yields the youngest age, a direct consequence of its higher inferred $H_0$. 
The $\Lambda$CDM values (shown in purple in Table~\ref{t1}) agree with the Starobinsky $f(R)$ results {to within about $1.2$ times the quoted uncertainties} for $\Omega_m$, $\omega_b$, $\omega_{cdm}$, $M_B$ and $t_0$ in all four combinations. The Hubble constant, however, is lower in the Starobinsky model than in $\Lambda$CDM for the same data {by $1.3$, $1.4$ and $1.6$ km s$^{-1}$ Mpc$^{-1}$ for PP, Union3 and DESY5, a shift larger than the uncertainty of a single fit, while it agrees for PPS (shift of $0.2$ km s$^{-1}$ Mpc$^{-1}$). Since the two models are fitted to the same data, these differences are shifts between two analyses and not discrepancies between independent estimates, so we do not assign a significance to them;} this reflects the negative correlation between $b$ and $H_0$ (Fig.~\ref{f2}). The cosmographic parameters, which are the quantities sensitive to $b$, are shifted with respect to their $\Lambda$CDM counterparts for PP, Union3 and DESY5: $q_0$ is less negative in the Starobinsky model ($q_0=-0.469^{+0.040}_{-0.019}$, $-0.458^{+0.037}_{-0.014}$ and $-0.437^{+0.020}_{-0.011}$, against $-0.542\pm0.012$, $-0.543\pm0.012$ and $-0.530\pm0.011$ in $\Lambda$CDM, for PP, Union3 and DESY5), while for PPS the two values are close ($-0.525^{+0.010}_{-0.023}$ against $-0.538\pm0.012$). Since the two models are fitted to the same observations and their covariance is not available, we do not assign a significance to these differences: they are shifts between two model-conditioned fits and not independent estimates, so they are not a measure of a physical departure from $\Lambda$CDM. The statistical evidence for $b>0$ is instead quantified by the boundary-aware likelihood-ratio test described above ($2.3\sigma$, $2.7\sigma$ and $4.1\sigma$ for PP, Union3 and DESY5) and by the model-comparison analysis of Sec.~\ref{s3b}. Thus the two models are statistically indistinguishable at the level of the background parameters for PPS only, while for the other three combinations the preference for $b>0$ is reflected in $H_0$ and in the kinematic parameters, which motivates the cosmographic diagnostics discussed below~\cite{r75,r76}.\\

\textit{Accuracy of the analytic approximation, Eq.~\eqref{Hz}.} All results presented here use the exact numerical background of Sec.~\ref{s2}; Eq.~\eqref{Hz} is not used in the likelihood. The same solver allows us to quantify the error of Eq.~\eqref{Hz} over the whole range of $b$: Fig.~\ref{f10} (Appendix~II) shows the maximum relative difference in $H^2(z)$ over $0\leq z\leq2$ as a function of $b$. For $0.30\leq\Omega_m\leq0.34$ the error is below $1.2\%$ for $b\leq0.8$, but reaches $2.6$--$3.3\%$ at $b=1$, $6$--$7\%$ at $b=1.2$ and $8.4$--$9.5\%$ at the upper end of the viable domain, $b=3\sqrt3/4$. At the posterior means of Table~\ref{t1} it amounts to $0.13\%$ (PPS), $1.5\%$ (PP), $2.3\%$ (Union3) and $4.5\%$ (DESY5), with the maximum near $z\simeq0.4$--$0.45$, i.e.\ in the redshift range most heavily weighted by the DESI-DR2 BAO and SNe~Ia data. Moreover, Eq.~\eqref{Hz} does not satisfy the flatness condition $E^2(z=0)=1$: at these points it gives $0.996$ (PP), $0.999$ (PPS), $0.999$ (Union3) and $1.008$ (DESY5), i.e.\ the effective $H(z=0)$ differs from the sampled $H_0$. The truncated expansion is therefore reliable only for $b\lesssim0.8$, and constraints on $b\gtrsim1$ obtained with it would not be trustworthy.

\begin{table}[hbt!]
	\caption{
		The ``Starobinsky $f(R)$'' and $\Lambda$CDM models acquired from the
		DESI-DR2+BBN+CC+PP, DESI-DR2+BBN+CC+PPS,
		DESI-DR2+BBN+CC+Union3, and DESI-DR2+BBN+CC+DESY5 datasets
		have constraints at 68\% and 95\% CL on a few chosen parameters. The distortion parameter $b$ is sampled over its  physically viable domain $0\leq b<3\sqrt3/4$} (see Sec.~\ref{s1}). The Starobinsky results are obtained with the exact numerical background (Sec.~\ref{s2}) and the viable prior $0\leq b\leq1.299$ ($b<3\sqrt3/4$); for PP, Union3 and DESY5 the upper $68\%$ limit of $b$ coincides with this limit. The $\chi^2_{\min}$ values are the best-fit (minimum) values of the chains of each model. $\Omega_m\equiv\Omega_b+\Omega_{cdm}=(\omega_b+\omega_{cdm})/h^2$ in all columns; the contribution of the massive neutrino ($m_\nu=0.06$ eV, $\Omega_\nu\simeq1.4\times10^{-3}$) is not included. The $\Lambda$CDM values of $q_0$, $j_0$ and $s_0$ are the exact functions of $\Omega_m$ of Eq.~\eqref{eq:qs_lcdm}: $q_0=-1+\frac32\Omega_m$, $j_0=1$, $s_0=1-\frac92\Omega_m$.{The values of $q_0$, $j_0$ and $s_0$ are computed with the exact derivatives of Eq.~\eqref{ode} (Sec.~IV and Appendix~III) for every sample of the chains. For $j_0$ of PPS the table gives the posterior mean ($0.980$) and, separately, the endpoints of the shortest $68\%$ credible interval, $[0.989,\,1.000]$, computed from the chain samples. The mean lies below the interval because the posterior is skewed: it is piled up against the $\Lambda$CDM value $j_0=1$ ($b=0$), which is also the physical upper limit ($j_0\leq1$ for $b\geq0$), with a tail towards lower $j_0$.} For PPS, $b=0.278^{+0.075}_{-0.27}$ is the binned interval $[0.008,0.353]$ returned by \texttt{MontePython}; computed from the chain samples the $68\%$ region is $[0,0.35]$, and $b<0.35$ is the integrated $68\%$ upper limit.
	
	\vspace{0.5cm}
	\label{t1}
	
	\centering
	\resizebox{\textwidth}{!}{
		\begin{tabular}{c|c|c|c|c}
			\hline
			
			\textbf{Data}
			& \textbf{DR2+BBN+CC+PP}
			& \textbf{DR2+BBN+CC+PPS}
			& \textbf{DR2+BBN+CC+Union3}
			& \textbf{DR2+BBN+CC+DESY5}
			\\
			\hline
			
			\textbf{Model}
			& \textbf{Starobinsky $f(R)$ Model}
			& \textbf{Starobinsky $f(R)$ Model}
			& \textbf{Starobinsky $f(R)$ Model}
			& \textbf{Starobinsky $f(R)$ Model}
			\\
			& \textcolor{purple}{\textbf{$\Lambda$CDM}}
			& \textcolor{purple}{\textbf{$\Lambda$CDM}}
			& \textcolor{purple}{\textbf{$\Lambda$CDM}}
			& \textcolor{purple}{\textbf{$\Lambda$CDM}}
			\\
			\hline
			
			$H_0\,[{\rm km}/{\rm s}/{\rm Mpc}]$
			& $67.61^{+0.53}_{-0.72}$
			& $69.73^{+0.53}_{-0.45}$
			& $67.51^{+0.51}_{-0.68}$
			& $67.36\pm 0.51$
			\\
			& \textcolor{purple}{$68.89\pm 0.477$}
			& \textcolor{purple}{$69.93\pm 0.43$}
			& \textcolor{purple}{$68.90\pm 0.47$}
			& \textcolor{purple}{$68.96\pm 0.47$}
			\\
			\hline
			
			$\Omega_{\rm m}$
			& $0.3064\pm 0.0077$
			& $0.3088\pm 0.0078$
			& $0.3088\pm 0.0082$
			& $0.3140\pm 0.0077$
			\\
			& \textcolor{purple}{$0.3050\pm 0.0077$}
			& \textcolor{purple}{$0.3082\pm 0.0078$}
			& \textcolor{purple}{$0.3044\pm 0.0080$}
			& \textcolor{purple}{$0.3136\pm0.0075$}
			\\
			\hline
			
			$M_B$
			& $-19.424^{+0.017}_{-0.020}$
			& $-19.365\pm 0.015$
			& $-19.498\pm 0.091$
			& $-19.410\pm 0.017$
			\\
			& \textcolor{purple}{$-19.395\pm 0.016$}
			& \textcolor{purple}{$-19.361\pm 0.014$}
			& \textcolor{purple}{$-19.463\pm 0.091$}
			& \textcolor{purple}{$-19.382\pm 0.017$}
			\\
			\hline
			
			$10^{2}\omega_b$
			& $2.235\pm 0.035$
			& $2.279\pm 0.034$
			& $2.235\pm 0.035$
			& $2.234\pm 0.035$
			\\
			& \textcolor{purple}{$2.233\pm 0.036$}
			& \textcolor{purple}{$2.276\pm 0.034$}
			& \textcolor{purple}{{$2.234\pm 0.036$}}
			& \textcolor{purple}{$2.232\pm 0.035$}
			\\
			\hline
			
			$\omega_{cdm}$
			& $0.1177\pm 0.0045$
			& $0.1274\pm 0.0044$
			& $0.1184\pm 0.0045$
			& $0.1202\pm 0.0044$
			\\
			& \textcolor{purple}{$0.1224\pm 0.0043$}
			& \textcolor{purple}{$0.1280\pm 0.0043$}
			& \textcolor{purple}{$0.1222\pm 0.0044$}
			& \textcolor{purple}{$0.1268\pm 0.0043$}
			\\
			\hline
			
			$b$
			& $0.89^{+0.40}_{-0.12}$
			& $0.278^{+0.075}_{-0.27}$
			& $0.967^{+0.33}_{-0.086} $
			& $1.11^{+0.19}_{-0.049}$
			\\
			& \textcolor{purple}{$-$}
			& \textcolor{purple}{$-$}
			& \textcolor{purple}{$-$}
			& \textcolor{purple}{$-$}
			\\
			\hline
			
			$q_{0}$
			& $-0.469^{+0.040}_{-0.019}$
			& {$-0.525^{+0.010}_{-0.023}$}
			& $-0.458^{+0.037}_{-0.014}$
			& $-0.437^{+0.020}_{-0.011}$
			\\
			& \textcolor{purple}{$-0.542\pm 0.012$}
			& \textcolor{purple}{$-0.538\pm 0.012$}
			& \textcolor{purple}{$-0.543\pm 0.012$}
			& \textcolor{purple}{$-0.530\pm 0.011$}
			\\
			\hline
			
			$j_{0}$
			& {$0.799^{+0.046}_{-0.144}$}
			& $0.980$, $[0.989,\,1.000]$
			& {$0.769^{+0.026}_{-0.114}$}
			& {$0.717^{+0.011}_{-0.061}$}
			\\
			& \textcolor{purple}{$1$}
			& \textcolor{purple}{$1$}
			& \textcolor{purple}{$1$}
			& \textcolor{purple}{$1$}
			\\
			\hline
			
			$s_{0}$
			& {$-0.376^{+0.107}_{-0.170}$}
			& {$-0.350^{+0.032}_{-0.076}$}
			& {$-0.421^{+0.082}_{-0.168}$}
			& {$-0.504^{+0.042}_{-0.108}$}
			\\
			& \textcolor{purple}{$-0.372\pm 0.035$}
			& \textcolor{purple}{$-0.387\pm 0.035$}
			& \textcolor{purple}{$-0.370\pm 0.036$}
			& \textcolor{purple}{$-0.411\pm 0.034$}
			\\
			\hline
			
			$t_{0}$
			& $13.76\pm 0.15$
			& $13.39\pm 0.13$
			& $13.74\pm 0.15$
			& $13.69\pm 0.15$
			\\
			& \textcolor{purple}{$13.62\pm 0.14$}
			& \textcolor{purple}{$13.37\pm 0.13$}
			& \textcolor{purple}{$13.62\pm 0.14$}
			& \textcolor{purple}{$13.50\pm 0.14$}
			\\
			\hline
			
			$\chi^{2}_{\min}$
			& $1432.72$ & $1336.22$ & $46.46$ & $1682.36$ \\ & \textcolor{purple}{$1438.00$} & \textcolor{purple}{$1336.19$} & \textcolor{purple}{$53.49$} & \textcolor{purple}{$1698.83$} \\
			\hline
			
		\end{tabular}
	}
\end{table}

Figure~\ref{f2} shows the two-dimensional marginalized posterior contours in the $b$--$H_0$ plane, with $b$ restricted to its  physically viable domain $0\leq b<3\sqrt3/4$ (Sec.~\ref{s1}). The PPS combination peaks closest to the $\Lambda$CDM limit $b=0$, consistent with the one-sided constraint $b=0.278^{+0.075}_{-0.27}$, while the PP, Union3, and DESY5 contours are shifted to larger $b$, reflecting the preference for $b>0$ noted above. All four contours show a negative correlation between $b$ and $H_0$: larger departures from $\Lambda$CDM are associated with lower inferred $H_0$ values~\cite{r77,r78}. The PPS combination is in the largest $H_0$ region, while Union3 and DESY5 prefer the lower $H_0$ values and have wider contours in the $b$ direction. The vertical dashed line at $b=0$ marks the  $\Lambda$CDM limit; only the PPS contour reaches this line within its $68\%$ confidence region, while the PP, Union3, and DESY5 contours are offset from it, consistent with the departure from $\Lambda$CDM reported above for these dataset combinations~\cite{r56,r57,r58}.  The width of the contours in the $b$ direction differs greatly among the datasets: the PPS combination provides the tightest constraint on how close $b$ is to zero, whereas the PP, Union3 and DESY5 contours extend up to the viability limit $b=3\sqrt3/4$ and are therefore bounded from above only by this limit, reflecting the different constraining power of these supernova compilations on the modified gravity sector~\cite{r92,r93}. This dependence of the $b$ constraint on the dataset emphasizes the importance of supernova calibration in testing deviations from $\Lambda$CDM through background cosmological observables~\cite{r60,r61,r62}. Because $b$ is restricted to $b\geq0$, these results should be interpreted as a one-sided departure from $\Lambda$CDM rather than a two-sided (positive/negative) degeneracy; the Starobinsky model remains statistically close to $\Lambda$CDM for the PPS combination, while showing a dataset-dependent preference for $b>0$ in the other three combinations~\cite{r51,r52,r81}.\\

\textbf{Cosmographic Analysis (Deceleration, Jerk, and Snap Parameters):-} The kinematic state of the universe can be characterized through the cosmographic parameters, namely the deceleration parameter $q_0$, the jerk parameter $j_0$, and the snap parameter $s_0$, which are defined as higher-order derivatives of the scale factor $a(t)$ with respect to cosmic 
time, expressed in terms of the Hubble parameter $H = \dot{a}/a$, defined as:

\begin{equation}
    q = -\frac{1}{H^2}\frac{\ddot{a}}{a} = -1 - \frac{\dot{H}}{H^2},
    \label{eq:q}
\end{equation}
 
\begin{equation}
    j = \frac{1}{H^3}\frac{\dddot{a}}{a} = \frac{\ddot{H}}{H^3} - 3q - 2,
    \label{eq:j}
\end{equation}
 
\begin{equation}
    s = \frac{1}{H^4}\frac{a^{(4)}}{a} = \frac{\dddot{H}}{H^4} + 4j + 3q(q+4) + 6,
    \label{eq:s}
\end{equation}
 
\noindent where dots denote derivatives with respect to cosmic time $t$, and all quantities are evaluated at the present epoch $z = 0$. We emphasize that, in contrast to a purely kinematic, model-independent cosmographic reconstruction (which would fit $a(t)$ directly to the distance data without assuming a functional form for $H(z)$), the values of $q_0$, $j_0$, and $s_0$ reported below are computed as derived (post-processed) parameters from the same Starobinsky $H(z)$ (exact numerical solution) and the same MCMC chains used to obtain the primary constraints in Table~\ref{t1}; they are functions of $b$ and $\Omega_m$ alone, and do not constitute an independent test of the model. For the flat $\Lambda$CDM model, the jerk parameter takes the fixed value $j_0 = 1$ irrespective of $\Omega_{m0}$, since it follows as an exact kinematic identity of the $\Lambda$CDM background. In contrast, the deceleration and snap parameters depend explicitly on the present matter density parameter,
\begin{equation}
    q_0 = -1 + \frac{3}{2}\Omega_{m0}, \qquad s_0 = 1 - \frac{9}{2}\Omega_{m0},
    \label{eq:qs_lcdm}
\end{equation}
and therefore serve as $\Omega_{m0}$-dependent reference points in the cosmographic analysis below; for the range $\Omega_{m0} \simeq 0.30$--$0.31$ favoured by the present data, this corresponds to $q_0 \simeq -0.53$ to $-0.55$ and $s_0 \simeq -0.37$ to $-0.41$.\\

{
\emph{Exact computation of $q_0$, $j_0$ and $s_0$.} The cosmographic parameters are evaluated from the exact background of Sec.~\ref{s2}, without any numerical differentiation of an interpolated $H(z)$. Writing $Y(N)\equiv E^2=H^2/H_0^2$ with $N=\ln a$ and primes for $d/dN$, Eqs.~\eqref{eq:q}--\eqref{eq:s} give, at $N=0$ (where $Y_0=1$),
\begin{align}
q_0&=-1-\frac{Y_0'}{2Y_0}, \qquad j_0=1+\frac{3Y_0'+Y_0''}{2Y_0}, \label{eq:qjsY}\\
s_0&=1+\frac{3Y_0'+2Y_0''}{Y_0}+\frac{Y_0'''}{2Y_0}+\frac{3Y_0'^{\,2}+Y_0'Y_0''}{4Y_0^2}. \nonumber
\end{align}
For a given $(\Omega_m,b)$, $Y_0'$ is taken from the converged solution of Eq.~\eqref{ode} (implicit Radau method, relative tolerance $10^{-9}$, $\Lambda/H_0^2$ fixed by shooting to $Y(0)=1$); $Y_0''$ is the right-hand side $G(Y,Y',N)$ of Eq.~\eqref{ode} evaluated at $N=0$; and $Y_0'''$ is obtained by differentiating this right-hand side along the solution, $Y'''=\partial_N G+\partial_Y G\,Y'+\partial_{Y'}G\,Y''$, with the partial derivatives evaluated analytically (complex-step method). The derivatives are therefore those of the differential equation itself, and no interpolation or numerical differentiation of $Y(N)$ enters. For $b=0$ the procedure returns exactly $q_0=-1+\frac32\Omega_m$, $j_0=1$ and $s_0=1-\frac92\Omega_m$, Eq.~\eqref{eq:qs_lcdm}. To apply it to the chains, $q_0$, $j_0$ and $s_0$ were tabulated on a grid of $0.27\leq\Omega_m\leq0.35$ (step $0.01$) and $17$ values of $b\in[0,3\sqrt3/4]$ (denser around $b\simeq0.3$--$0.7$), and interpolated with cubic splines in $(\Omega_m,b^2)$ to every sample of the chains after burn-in. At $16$ random off-grid points the splines differ from the direct solution by at most $7\times10^{-6}$ ($q_0$), $3\times10^{-5}$ ($j_0$) and $9\times10^{-5}$ ($s_0$). The tests of the numerical solution (tolerance, initial redshift, step-size test of the derivatives) are given in Appendix~III.

Numerical derivatives of the interpolated background $H(z)$ are not accurate enough for derivatives of third and fourth order. We therefore compute $q_0$, $j_0$ and $s_0$ for every sample of the chains with the exact derivatives described above (the primary likelihood chains are unaffected). At $20$ randomly chosen posterior samples (five for each dataset combination) the values of $q_0$ obtained by numerical differentiation agree with the exact ones within $2\times10^{-4}$, whereas the numerically differentiated $j_0$ is larger than the exact value by $0.025$--$0.033$; in particular, a value $j_0>1$ for PPS would be an artefact of this bias, since $j_0\leq1$ for all $b\geq0$ in the viable domain.}

\begin{figure}[hbt!]
    \centering
(a)\includegraphics[width=0.45\linewidth]{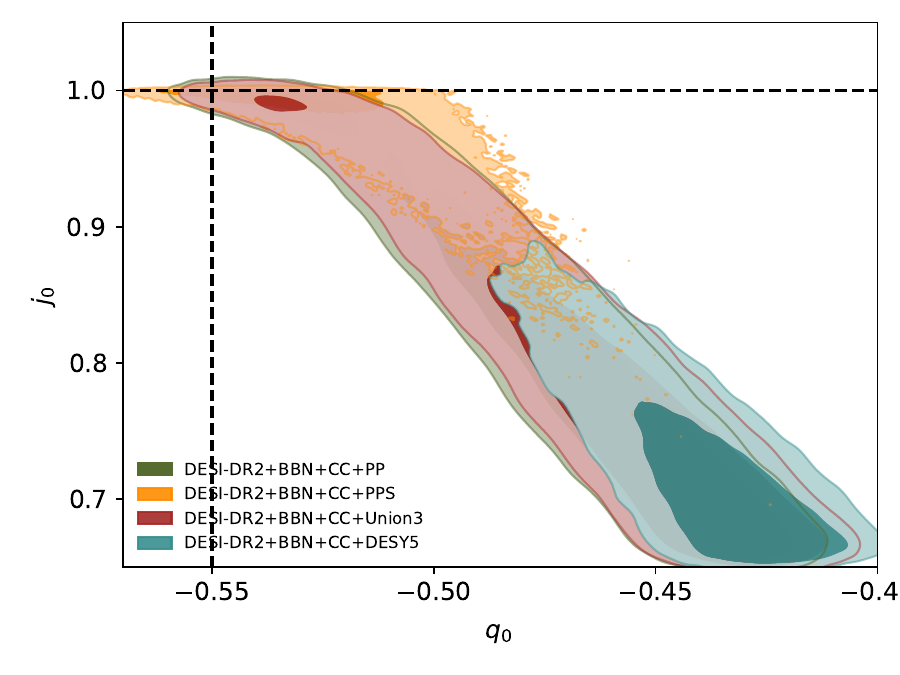}
(b)\includegraphics[width=0.45\linewidth]{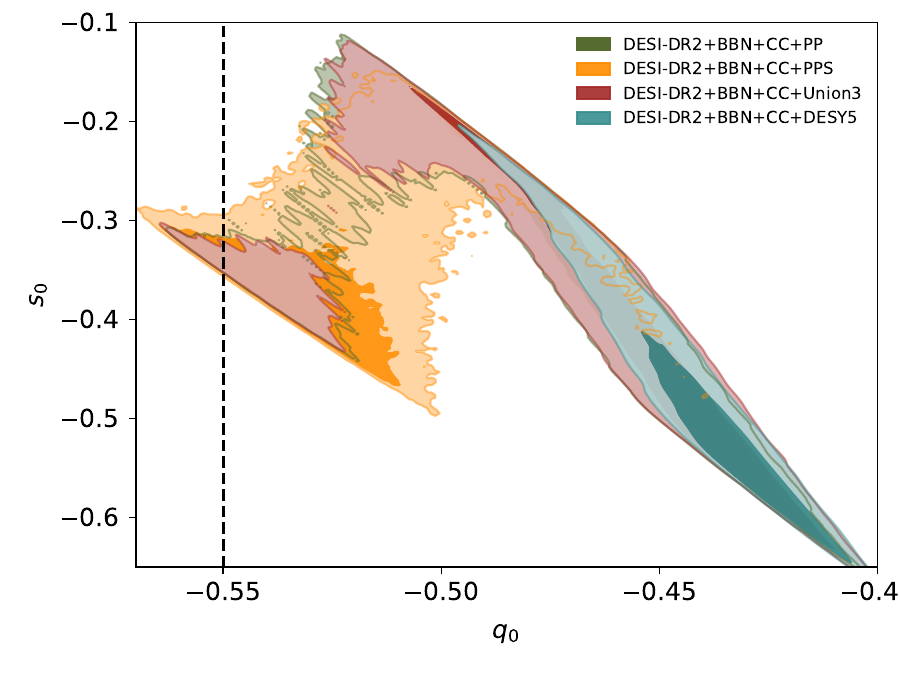}
(c)\includegraphics[width=0.45\linewidth]{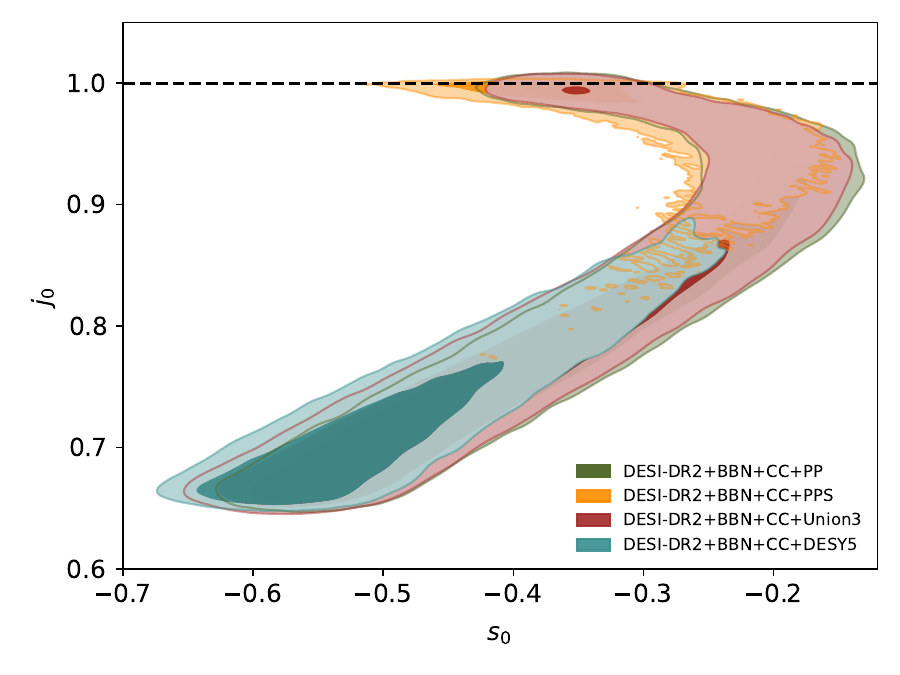}
\caption{Two-dimensional marginalized posterior contours at 68\% and 95\% CL in the cosmographic parameter planes: (a) $j_0$--$q_0$, (b) $s_0$--$q_0$, and (c) $j_0$--$s_0$, 
obtained from the Starobinsky $f(R)$ gravity model for four dataset combinations: 
DESI-DR2+BBN+CC+PP, DESI-DR2+BBN+CC+PPS, DESI-DR2+BBN+CC+Union3, and DESI-DR2+BBN+CC+DESY5. The horizontal and vertical dashed lines denote the $\Lambda$CDM reference values, with $j_0 = 1$ exactly and $q_0$, $s_0$ evaluated at the best-fit $\Omega_{m0}$ of each dataset combination (see Table~\ref{t1}).}
\label{f3}
\end{figure}

\begin{figure}[hbt!]
    \centering
\includegraphics[width=1\linewidth]{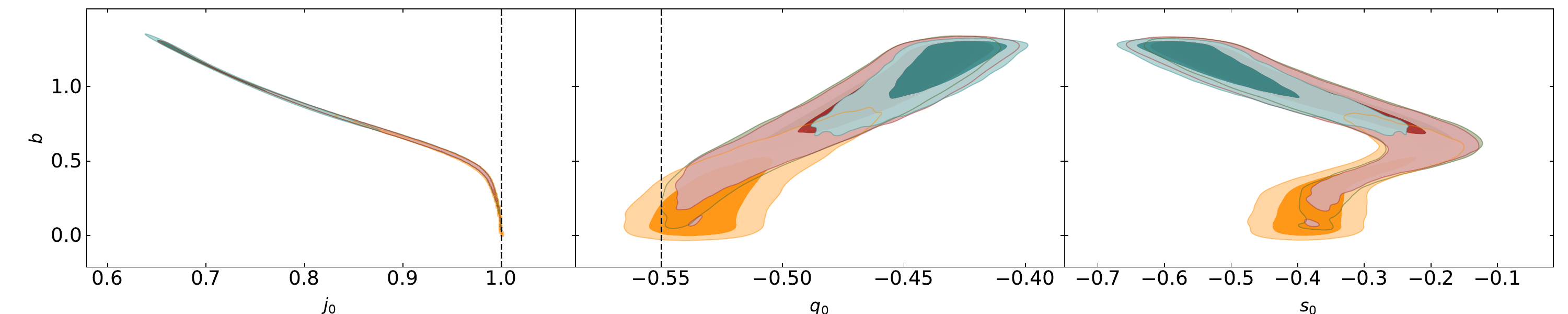}
    \caption{Two-dimensional marginalized posterior contours at 68\% and 95\% CL in the 
    $b$-$j_0$, $b$-$q_0$, and $b$-$s_0$ planes obtained from the Starobinsky $f(R)$ gravity model 
    for four dataset combinations: DESI-DR2+BBN+CC+PP, DESI-DR2+BBN+CC+PPS, 
    DESI-DR2+BBN+CC+Union3, and DESI-DR2+BBN+CC+DESY5. The vertical dashed lines indicate the $\Lambda$CDM reference values, with $j_0 = 1$ exactly and $q_0$, $s_0$ evaluated at the best-fit $\Omega_{m0}$ of each dataset combination.}
    \label{f4}
\end{figure}

Figure~\ref{f3} shows the two-dimensional posterior contours in the $j_0$--$q_0$, $s_0$--$q_0$ and $j_0$--$s_0$ planes for the cosmographic parameters planes. The dashed lines mark the $\Lambda$CDM reference values, with $j_0 = 1$ exactly (independent of $\Omega_{m0}$), while $q_0$ and $s_0$ are shown for the best-fit $\Omega_{m0}$ of each dataset combination via Eq.~(\ref{eq:qs_lcdm}) (see also Table~\ref{t1}). From Table~\ref{t1}, the deceleration 
parameter $q_0$ is negative across all dataset combinations, confirming the 
current accelerated expansion of the universe~\cite{r66,r67,r68}. The PPS combination yields {$q_0 = -0.525^{+0.010}_{-0.023}$}, closest to the $\Lambda$CDM reference ($q_0 \simeq -0.538$ for its best-fit $\Omega_{m0}$), while PP, Union3 and DESY5 give less negative values ($-0.469^{+0.040}_{-0.019}$, $-0.458^{+0.037}_{-0.014}$ and $-0.437^{+0.020}_{-0.011}$), indicating a weaker present acceleration than in $\Lambda$CDM, as a direct consequence of the preference for $b>0$. {The jerk parameter has posterior mean $\langle j_0\rangle=0.980$} for PPS, with a shortest $68\%$ interval $[0.989,\,1.000]$ (the mean lies below the interval because of the skewed posterior) that ends at the $\Lambda$CDM value $j_0=1$ (corresponding to the boundary $b=0$), so that PPS is consistent with the $\Lambda$CDM kinematics. For PP, Union3 and DESY5 we find sub-unity values, $0.799^{+0.046}_{-0.144}$, $0.769^{+0.026}_{-0.114}$ and $0.717^{+0.011}_{-0.061}$: the upper ends of the $68\%$ intervals ($0.844$, $0.795$ and $0.728$) lie below $j_0=1$, i.e.\ $j_0=1$ is outside the $68\%$ range for all three, in line with the fact that the $68\%$ intervals of $b$ do not reach $b=0$ for these combinations, since $j_0=1$ if and only if $b=0$ (the exact $j_0$ decreases monotonically with $b$ and never exceeds unity). The departure from the $\Lambda$CDM kinematic history has its upper end set by the viability limit $b<3\sqrt3/4$~\cite{r69,r70}. A strong one-dimensional degeneracy is evident 
in all three panels, with all four dataset contours closely overlapping along a 
narrow curved band. The snap parameter $s_0$ is negative for all four dataset combinations, consistent with the $\Omega_{m0}$-dependent $\Lambda$CDM expectation $s_0 = 1-\frac{9}{2}\Omega_{m0} \simeq -0.37$ to $-0.41$ over the range of $\Omega_{m0}$ favoured by the data. {All four combinations give broad $s_0$ posteriors that agree with their respective $\Lambda$CDM references within the quoted $68\%$ uncertainties (a shift of the central values, not a statistically established discrepancy)}: $s_0=-0.350^{+0.032}_{-0.076}$ (PPS) versus $-0.387\pm0.035$, and $s_0=-0.376^{+0.107}_{-0.170}$, $-0.421^{+0.082}_{-0.168}$ and $-0.504^{+0.042}_{-0.108}$ for PP, Union3 and DESY5 versus $-0.372$, $-0.370$ and $-0.411$. The large uncertainties reflect the fact that $s_0$ is not a monotonic function of $b$ (see Fig.~\ref{f4}). {Overall, Figure~\ref{f3} shows that the Starobinsky $f(R)$ model reproduces a kinematic expansion history compatible with the standard cosmological model for PPS (with $j_0$ piled up against $j_0=1$), whereas the PP, Union3 and DESY5 contours are displaced along the degeneracy band towards less negative $q_0$ and lower $j_0$, while $s_0$ stays compatible with its $\Lambda$CDM value within its broad uncertainty.} The tight one-dimensional 
band structure visible in all three panels is a direct consequence of the 
analytical relationships between the cosmographic parameters in the 
Starobinsky model, where $q_0$, $j_0$, and $s_0$ are all functionally 
dependent on $b$ and $\Omega_m$~\cite{r78,r79,r80}. The observed overlap 
of all four dataset contours along this band implies that the kinematic 
state of the universe is robustly determined by the DESI-DR2+BBN+CC 
data baseline, and that the choice of supernova compilation primarily 
shifts the position along the band rather than broadening it~\cite{r75,r76}.\\

Figure~\ref{f4} displays the two-dimensional posterior contours in the $b$--$j_0$, 
$b$--$q_0$, and $b$--$s_0$ planes, with vertical dashed lines marking the 
$\Lambda$CDM reference values ($j_0 = 1$ exactly, $q_0$ and $s_0$ evaluated at the best-fit $\Omega_{m0}$ of each dataset combination). 
Since $b$ is restricted to its  physically viable domain $0\leq b<3\sqrt3/4$, the contours in all three panels exhibit a one-sided, fan-shaped structure that narrows sharply as $b\to0$ and broadens towards larger $b$, rather than the two-sided (butterfly) structure that would result from an unrestricted, symmetric prior on $b$. This behavior reflects the fact 
that the cosmographic parameters are tightly constrained near the $\Lambda$CDM limit 
($b \approx 0$), while larger deviations in $b$ are associated with a wider 
range of kinematic histories~\cite{r74,r75,r76}. The PPS combination is notably more compact in all three planes, peaking closest to $b=0$ and to the $\Lambda$CDM reference values, consistent with its one-sided constraint $b=0.278^{+0.075}_{-0.27}$, confirming its superior constraining 
power compared to the other datasets. The strong correlation between $b$ and 
each of the cosmographic parameters $j_0$, $q_0$, and $s_0$ demonstrates that 
the distortion parameter directly governs the kinematic state of the universe 
in this model: as $b$ departs from zero, the expansion history deviates 
measurably from the standard $\Lambda$CDM trajectory~\cite{r77,r78}. {For $q_0$ and $j_0$ this departure is monotonic in $b$ ($q_0$ increases and $j_0$ decreases with $b$), whereas $s_0(b)$ is not: for $\Omega_m=0.31$, $s_0$ rises from $-0.395$ at $b=0$ to a maximum $\simeq-0.21$ at $b\simeq0.6$, returns to the $\Lambda$CDM value near $b\simeq0.9$ and decreases to $\simeq-0.58$ at $b=3\sqrt3/4$.} 
This is consistent with the departure from $\Lambda$CDM reported above for the PP, Union3, and DESY5 combinations, whose contours are correspondingly offset from the $\Lambda$CDM reference values in all three planes, while the PPS combination remains statistically close to them~\cite{r56,r57,r58}. 
It is worth noting that the pinched shape in the $b$--$q_0$ plane is 
particularly pronounced, indicating that the deceleration parameter is the most sensitive cosmographic probe of the deviation from $\Lambda$CDM in this 
model~\cite{r78,r79}. Because $b$ is sampled only over its physically admissible domain, these contours reflect a genuine one-sided departure from $\Lambda$CDM for three of the four dataset combinations, rather than a sign degeneracy; no two-sided (positive/negative) interpretation applies within this parameterization~\cite{r80,r81}.\\

\begin{figure}[hbt!]
    \centering
\includegraphics[width=1\linewidth]{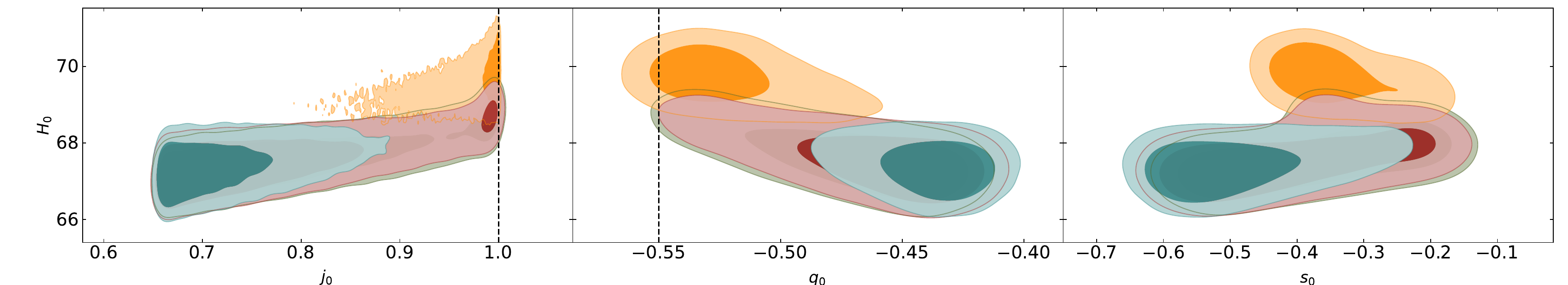}
    \caption{Two-dimensional marginalized posterior contours at 68\% and 95\% CL in the $H_0$-$j_0$, $H_0$-$q_0$, and $H_0$-$s_0$ planes obtained from the Starobinsky $f(R)$ gravity model for four dataset combinations: DESI-DR2+BBN+CC+PP, DESI-DR2+BBN+CC+PPS, DESI-DR2+BBN+CC+Union3, and DESI-DR2+BBN+CC+DESY5. The 
    vertical dashed lines indicate the $\Lambda$CDM reference values ($j_0 = 1$ exactly, $q_0$ and $s_0$ evaluated at the best-fit $\Omega_{m0}$ of each dataset combination)}.
    \label{f5}
\end{figure}

Figure~\ref{f5} shows the two-dimensional posterior contours in the $H_0$--$j_0$, 
$H_0$--$q_0$, and $H_0$--$s_0$ planes, with vertical dashed lines indicating the 
$\Lambda$CDM reference values. A clear positive correlation is observed between 
$H_0$ and $j_0$, and between $H_0$ and $s_0$, while $H_0$ and $q_0$ exhibit a 
negative correlation, consistent with the known degeneracy structure in 
cosmographic parameter estimation~\cite{r69,r70,r71}. The PPS combination is sharply peaked near the $\Lambda$CDM reference values with the 
highest $H_0$, while the PP, Union3, and DESY5 contours are elongated along the $j_0$ and $q_0$ directions, reflecting their broader posterior distributions and lower inferred $H_0$ values. Indeed, the PP, Union3 and DESY5 samples show less negative $q_0$ and $j_0$ smaller than unity, i.e.\ a kinematic evolution that differs from the $\Lambda$CDM path~\cite{r72,r73}. It should be stressed that the correlation of $H_0$ with cosmographic parameters reveals the nature of the $H_0$ tension, namely the fact that it is connected with the kinematic evolution of the Universe at its late times and that differences among the posteriors obtained with the different supernova compilations are consistent with dataset dependence, possibly related to differences in calibration/systematics~\cite{r31,r32,r35}. The elongated contour shape in the $H_0$--$q_0$  of PP, Union3, and DESY5 samples means that the precision of measurement of  $H_0$ leads to the better determination of $q_0$ and confirms the well-known relation between these two cosmological observables~\cite{r70,r71}. Therefore, we can conclude that the future calibration of supernovae and the precise $H_0$ measurement will result in more precise cosmographic constraints of the Starobinsky $f(R)$ gravity~\cite{r75,r76}.

\begin{figure}[hbt!]
    \centering
\includegraphics[width=1\linewidth]{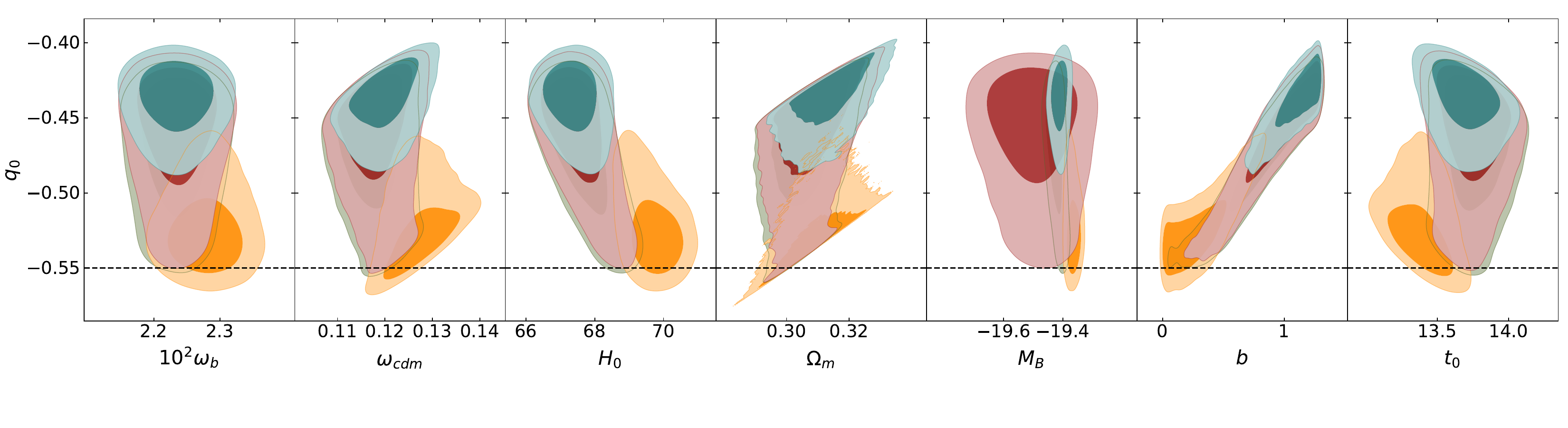}
    \caption{Two-dimensional marginalized posterior contours at 68\% and 95\% CL between the deceleration parameter $q_0$ and the cosmological parameters $\omega_b$, $\omega_{cdm}$, 
    $H_0$, $\Omega_m$, $M_B$, $b$, and $t_0$ for the Starobinsky $f(R)$ gravity model using four dataset combinations. The horizontal dashed line marks the $\Omega_{m0}$-dependent $\Lambda$CDM reference value $q_0 = -1+\frac{3}{2}\Omega_{m0}$.}
    \label{f6}
\end{figure}

Figure~\ref{f6} presents the two-dimensional posterior contours between the 
deceleration parameter $q_0$ and all other cosmological parameters, with the 
horizontal dashed line marking the $\Omega_{m0}$-dependent $\Lambda$CDM reference value $q_0 = -1+\frac{3}{2}\Omega_{m0}$ ($\simeq -0.53$ to $-0.55$ for the $\Omega_{m0}$ range favoured by the data). 
The PPS combination consistently yields the most negative $q_0$, 
sitting closest to the $\Lambda$CDM reference across all parameter planes, 
while Union3 and DESY5  prefer less negative values of $q_0$, 
indicating a weaker inferred acceleration. A negative correlation is evident 
between $q_0$ and $H_0$: datasets that prefer higher $H_0$ also tend to 
favour more negative $q_0$, consistent with a stronger late-time acceleration 
at higher expansion rates~\cite{r66,r67,r68}. The $q_0$--$b$ plane again 
displays the characteristic pinched structure, confirming that the deceleration 
parameter is tightly constrained near $b = 0$ and broadens with increasing 
departure from $\Lambda$CDM~\cite{r77,r78}. The $q_0$--$M_B$ contours show that 
Union3 occupies a distinctly broader and more negative $M_B$ region, reflecting the weaker constraint on $M_B$ from this compilation~\cite{r92}. Overall, 
the constraints on $q_0$ across all dataset combinations confirm the current accelerated expansion of the universe and demonstrate that the Starobinsky $f(R)$ model reproduces this behaviour with a present acceleration that is consistent with the $\Lambda$CDM expectation for PPS and weaker than it for PP, Union3 and DESY5~\cite{r47,r48}. The $q_0$--$\omega_{cdm}$ plane reveals 
a mild negative correlation, consistent with the fact that a higher cold dark 
matter density slows down the expansion and reduces the degree of acceleration~\cite{r31,r32}. 
The $q_0$--$t_0$ contours show that datasets favouring lower $H_0$ and less 
negative $q_0$ also tend to prefer older universes, reflecting the well-known 
inverse relationship between the Hubble constant and the age of the 
universe~\cite{r21,r35}. Taken together, Figure~\ref{f6} demonstrates that 
$q_0$ serves as a powerful cosmographic bridge between the kinematic and 
physical parameter spaces in the Starobinsky model~\cite{r78,r79,r80}.

\begin{figure}[hbt!]
    \centering
\includegraphics[width=1\linewidth]{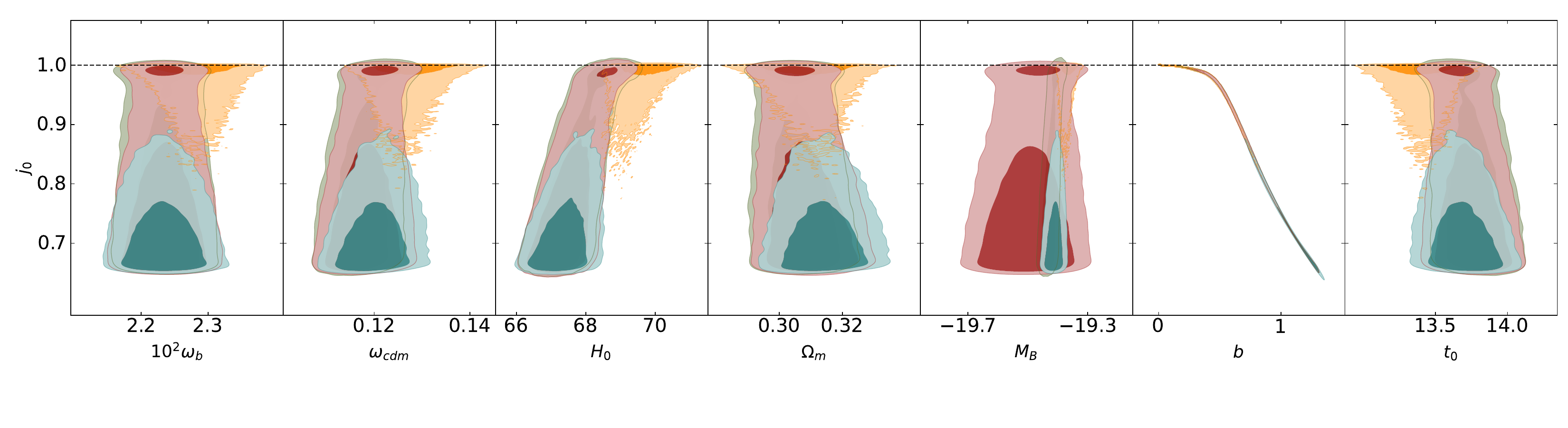}
    \caption{Two-dimensional marginalized posterior contours at 68\% and 95\% CL between the jerk parameter $j_0$ and the cosmological parameters $\omega_b$, $\omega_{cdm}$, $H_0$, $\Omega_m$, $M_B$, $b$, and $t_0$ for the Starobinsky $f(R)$ gravity model using four 
    dataset combinations. The horizontal dashed line marks the $\Lambda$CDM reference value $j_0 = 1$}
    \label{f7}
\end{figure}

Figure~\ref{f7} shows the two-dimensional posterior contours between the jerk 
parameter $j_0$ and all other cosmological parameters, with the horizontal 
dashed line marking the $\Lambda$CDM reference value $j_0 = 1$. PPS stays well within the vicinity of j0=1 for all planes, demonstrating good consistency with the cosmological standard model. In comparison, PP, Union3, and DESY5 samples have wider distributions of the parameter with $j_0$ below unity, implying a deviation from $\Lambda$CDM~\cite{r69,r70}. A significant positive correlation between $j_0$ and $H_0$ can be observed, which is in accordance with the degeneracy pattern of the cosmographic parameters presented in Figure~\ref{f5} – an increase in the expansion rate corresponds to jerk closer to unity~\cite{r71,r72}. A $j_0$--$b$ plane reflects the typical pinched distribution, confirming the result that $j_0$ approaches the $\Lambda$CDM value with $b$ going to zero~\cite{r77,r78}. The $j_0$--$M_B$ contours demonstrate that Union3 prefers a wider interval of admissible values for both parameters, which is reasonable, given the weaker constraint on $M_B$ from this compilation~\cite{r92}. Thus, the constraints on $j_0$ show that the Starobinsky $f(R)$ model reproduces the $\Lambda$CDM kinematics for PPS, while for PP, Union3 and DESY5 it predicts $j_0<1$ as a consequence of $b>0$~\cite{r56,r57,r58}. It should be noted that $j_0$--$\Omega_m$ contours show a weak negative correlation a higher matter density makes the universe slower in switching from deceleration to acceleration and hence lower the jerk value~\cite{r74,r75}. As it follows from the $j_0$--$t_0$ plane, samples supporting sub-unity values of $j_0$ also support a slightly greater age of the universe, reflecting the fact that the transition to the de Sitter attractor is slower in models with lower expansion rates~\cite{r21,r35}. Taken together, the results of multi-parameter correlation analysis corroborate the interpretation of $j_0$ as a powerful discriminant between the Starobinsky model and $\Lambda$CDM, especially in combination with SN data~\cite{r76,r77}.\\

\begin{figure}[hbt!]
    \centering
\includegraphics[width=0.9\linewidth]{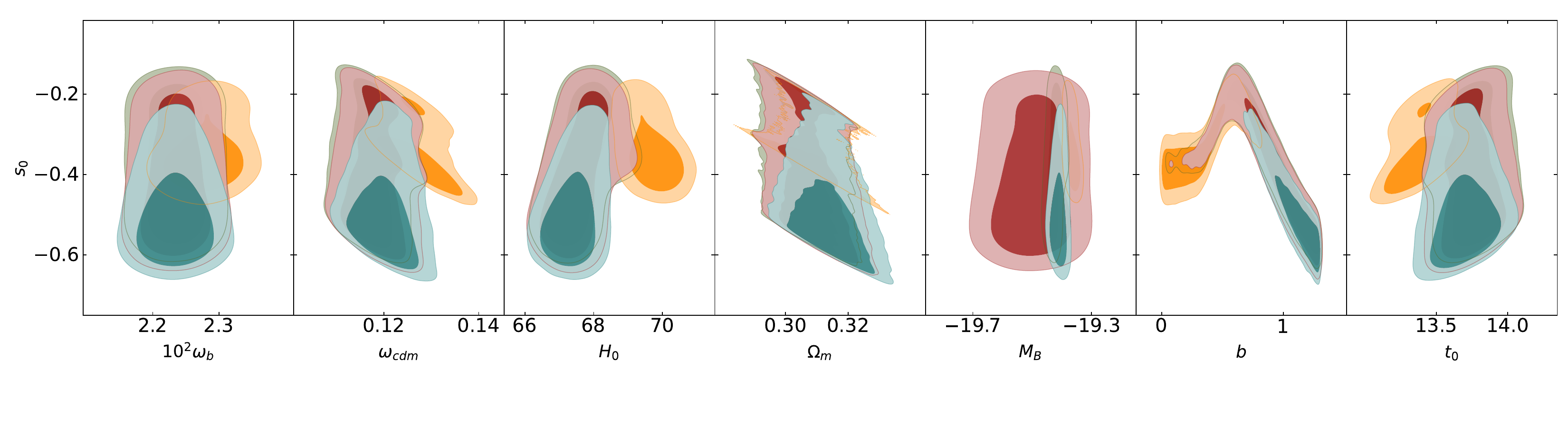}
    \caption{Two-dimensional marginalized posterior contours at 68\% and 95\% CL between the snap parameter $s_0$ and the cosmological parameters $\omega_b$, $\omega_{cdm}$, $H_0$, $\Omega_m$, $M_B$, $b$, and $t_0$ for the Starobinsky $f(R)$ gravity model using four dataset combinations. The horizontal dashed line marks the $\Lambda$CDM reference 
    value $s_0 = 1-\frac{9}{2}\Omega_{m0}$, evaluated at the best-fit $\Omega_{m0}$ of each dataset combination.}
    \label{f8}
\end{figure}

In Figure~\ref{f8}, we present the two-dimensional posterior contours for the snap parameter $s_0$ with respect to all other cosmological parameters. The horizontal dashed line in each panel marks the $\Omega_{m0}$-dependent $\Lambda$CDM reference value $s_0 = 1-\frac{9}{2}\Omega_{m0}$. {As seen in all panels, the posteriors of all four combinations are broad and compatible with this reference within the quoted $68\%$ uncertainties}. For PPS, $s_0=-0.350^{+0.032}_{-0.076}$ compared to the $\Lambda$CDM expectation $s_0=-0.387\pm0.035$ for its best-fit $\Omega_{m0}$; for PP, Union3 and DESY5 we obtain $s_0=-0.376^{+0.107}_{-0.170}$, $-0.421^{+0.082}_{-0.168}$ and $-0.504^{+0.042}_{-0.108}$, against the references $-0.372$, $-0.370$ and $-0.411$, i.e. the central values are shifted (towards more negative $s_0$ for Union3 and DESY5, less negative for PPS), but in all cases the reference lies inside the quoted $68\%$ uncertainty. These are shifts in central values, not statistically established discrepancies ~\cite{r69,r70,r71,r72,r73}. {The $s_0$--$b$ plane has a pinched form near $b=0$, where $s_0$ approaches its $\Lambda$CDM value; for larger $b$ the relation is not monotonic: $s_0$ first rises above the $\Lambda$CDM reference (maximum at $b\simeq0.6$), returns to it near $b\simeq0.9$ and falls below it for larger $b$ (Fig.~\ref{f4})}~\cite{r77,r78}. From the contours of the $s_0$--$H_0$ and $s_0$--$\Omega_m$ planes, one can see that the data sets that prefer the larger $\Omega_m$ and smaller $H_0$ also give more negative values of the $s_0$, as was predicted by the cosmographic degeneracy of the Starobinsky model~\cite{r74,r75,r76}. Thus, the bounds on the snap parameter show that the Starobinsky $f(R)$ model is kinematically consistent with $\Lambda$CDM for PPS, while for the other three combinations the central values of $s_0$ are shifted with respect to the $\Lambda$CDM values, but remain compatible with them within the quoted $68\%$ uncertainties, so that the snap parameter does not by itself establish a departure from $\Lambda$CDM~\cite{r56,r57,r58}. Finally, one sees from the $s_0$--$M_B$ contours that Union3 represents the largest area in this plane, reflecting the weaker constraint on $M_B$ from this compilation, whose origin we have not isolated~\cite{r92,r93}. The $s_0$--$t_0$ plane shows a mild negative 
correlation, with older universes preferring slightly lower $s_0$, consistent 
with a more gradual evolution of the equation of state at late times~\cite{r21,r35}. 
Taken together, the constraints on $s_0$ presented in Figure~\ref{f8} demonstrate 
that the Starobinsky model's higher-order kinematic properties are fully 
compatible with the current observational data, further strengthening its 
status as a viable and theoretically well-motivated alternative to 
$\Lambda$CDM~\cite{r51,r52,r81}.

\section{Statistical Model Comparison}
\label{s3b}

The Starobinsky $f(R)$ model has one additional free parameter $(b)$ relative to $\Lambda$CDM, so a modest reduction in $\chi^2_{\min}$ is expected even if this extra parameter is not required by the data (Table~\ref{t1}). A meaningful comparison between the two models must therefore penalize the additional parameter rather than relying on $\chi^2_{\min}$ alone. We assess this using three complementary statistics: the Akaike Information Criterion (AIC), the Bayesian Information Criterion (BIC), and the Bayesian evidence.
\emph{AIC and BIC.} We define $\mathrm{AIC}=\chi^2_{\min}+2k$ and $\mathrm{BIC}=\chi^2_{\min}+k\ln N$, with $k$ the number of free parameters and $N$ the total number of data points entering the likelihood (CC, DESI-DR2 BAO, BBN, and the relevant SN compilation combined): $N=1749$ for PP and PPS ($1701$ SN, $33$ CC, $13$ BAO and $2$ BBN data), $N=70$ for Union3 ($22$ binned SN distance moduli plus the same $48$ other data) and $N=1877$ for DESY5 ($1829$ SN plus $48$). Since the Starobinsky model has one additional parameter relative to $\Lambda$CDM, $\Delta\mathrm{AIC}=\Delta\chi^2_{\min}+2$ and $\Delta\mathrm{BIC}=\Delta\chi^2_{\min}+\ln N$, where $\Delta X\equiv X_{\rm Star}-X_{\Lambda\rm CDM}$ throughout. Using the $\chi^2_{\min}$ values of Table~\ref{t1} we obtain the $\Delta\mathrm{AIC}$ and $\Delta\mathrm{BIC}$ values listed in Table~\ref{t2}. All statistics in this section are computed from the chains obtained with the exact background. A negative $\Delta$AIC or $\Delta$BIC favours the Starobinsky model and a positive one favours $\Lambda$CDM; we interpret $|\Delta|<2$ as inconclusive, $2$--$6$ as mild (positive), $6$--$10$ as strong and $>10$ as very strong support~\cite{r104,r105}.
\emph{Bayesian evidence.} We additionally compute the Bayesian evidence $\ln\mathcal{Z}$ for each model and dataset combination using the $k$-nearest-neighbour estimator \texttt{MCEvidence}~\cite{r101}, applied directly to the converged MCMC chains. For each case we verified that the estimate is stable with respect to the number of nearest neighbours $k$ used in the algorithm, with $\ln\mathcal{Z}$ varying by less than $0.08$ across $k=1$--$4$ in every case. This tests only the numerical stability of the estimator, not its dependence on the priors, which we discuss below. The resulting Bayes factors, $\ln B\equiv\ln\mathcal{Z}_{\rm Star}-\ln\mathcal{Z}_{\Lambda\rm CDM}$, are listed in Table~\ref{t2} together with their interpretation on the Jeffreys/Kass--Raftery scale. \texttt{MCEvidence} returns $\ln\mathcal{Z}=\ln\int\mathcal{L}\,d\theta-\ln V_{\rm prior}$, where the prior volume $V_{\rm prior}$ is an input. It was run for both models with the default $V_{\rm prior}=1$, after removing the first $30\%$ of every chain of both models as burn-in and keeping only the sampled parameters (the derived parameters are functions of the sampled ones and must be excluded), i.e.\ it returns $\ln Z^{\rm unit}$ of Eq.~\eqref{lnBprior} and contains no prior volume. The Starobinsky chains were run with the viable prior $0\leq b\leq1.299$, so that the proper Bayes factor is $\ln B=\ln Z^{\rm unit}_{\rm Star}-\ln Z^{\rm unit}_{\Lambda{\rm CDM}}-\ln(3\sqrt3/4)$, where the last term is $-0.26$. The resulting values are $\ln B=+2.09$ (PP), $-1.08$ (PPS), $+2.56$ (Union3) and $+6.57$ (DESY5), i.e.\ $2\ln B=4.18$, $-2.16$, $5.11$ and $13.15$ (Table~\ref{t2}); on the Jeffreys/Kass--Raftery scale these are positive support for the Starobinsky model for PP and Union3, positive (marginal) support for $\Lambda$CDM for PPS, and decisive support for the Starobinsky model for DESY5, all conditional on the prior $b\in[0,3\sqrt3/4)$. Relative to the naive $\chi^2$-only expectation $-\Delta\chi^2_{\min}/2$ ($+2.64$, $-0.02$, $+3.52$, $+8.24$ for PP, PPS, Union3, DESY5), the Occam penalty is $0.6$, $1.1$, $1.0$ and $1.7$, respectively, as expected for a parameter whose prior is wider than its posterior.

\emph{Prior dependence.} The evidence for the additional parameter is intrinsically sensitive to the prior on $b$. The upper limit $b<3\sqrt3/4$ is not a free choice but the viability limit of Sec.~\ref{s1}. Within it we chose a flat prior in $b$ because $b$ is the dimensionless deformation parameter in terms of which the model is defined (Eq.~\eqref{18}) and in which the $\Lambda$CDM limit is the regular point $b=0$ at the edge of the prior; a prior flat in $\lambda=2/b$ would instead place almost all of its mass at $b\to0$, is not normalizable down to $b=0$ and requires an arbitrary cut-off $\lambda_{\max}$. We test the sensitivity of $\ln B$ to the prior by re-weighting the chains (no new runs are needed): for a flat prior on $[0,b_{\max}']$ one has $\ln B(b'_{\max})=\ln B_{\rm unit}+\ln P(b<b_{\max}')-\ln b'_{\max}$, with $B_{\rm unit}$ the ratio of the evidences computed with unit prior volume and $P$ the posterior mass below $b'_{\max}$, and for a prior flat in $\lambda$ on $[8/(3\sqrt3),\lambda_{\max}]$ one re-weights each sample by the corresponding density. The results are shown in Table~\ref{t3}. For flat priors with $b'_{\max}$ between $0.6$ and $1.299$, $\ln B$ varies between $+1.0$ and $+2.1$ (PP), $-0.4$ and $-1.1$ (PPS), $+1.0$ and $+2.6$ (Union3), and $+2.4$ and $+6.6$ (DESY5). Priors flat in $\lambda=2/b$, which concentrate the prior mass at small $b$, give $\ln B=+2.1$ to $+0.6$ (PP), $-1.5$ to $-0.1$ (PPS), $+2.4$ to $+0.8$ (Union3) and $+6.2$ to $+3.5$ (DESY5) for $\lambda_{\max}=5$--$50$. Hence, over all the priors tested, the evidence in favour of the Starobinsky model is clear only for DESY5 ($\ln B\geq+2.4$, i.e.\ $2\ln B\geq4.9$); for PP and Union3 it ranges from inconclusive to positive, depending on the prior; and for PPS it never favours the extra parameter. Since the upper limit of the prior is physical, it cannot be widened; the PP, Union3 and DESY5 likelihoods prefer values of $b$ at or beyond this limit, so that their posteriors inside the viable domain rise towards $b\to3\sqrt3/4$.

\emph{Uncertainty.} The variation with $k$ tests the stability of the estimator but is not by itself an uncertainty on $\ln B$. We therefore also run \texttt{MCEvidence} separately on each of the four independent chains of each model (same settings, $k=4$), and take $\sigma_{\ln B}=\sqrt{\sigma^2_{\rm Star}+\sigma^2_{\Lambda{\rm CDM}}}$, with $\sigma$ the standard deviation of $\ln\mathcal{Z}$ over the chains. This chain-to-chain scatter is $\leq0.01$ for all four dataset combinations (e.g.\ $\ln\mathcal{Z}_{\rm Star}=-728.26,-728.26,-728.25,-728.26$ for PP). Adding in quadrature the variation of $\ln\mathcal{Z}$ with $k=1$--$4$ (at most $0.06$ per model), the total numerical uncertainty is $\sigma_{\ln B}=0.05$ (PP), $0.04$ (PPS), $0.07$ (Union3) and $0.06$ (DESY5) (Table~\ref{t2}). These are numerical errors of the estimator only; they do not include its systematic bias, and they are much smaller than the dependence of $\ln B$ on the prior of $b$ (Table~\ref{t3}), which is the dominant uncertainty and the reason why we do not draw physical conclusions from the Bayes factors alone.

We stress that all Bayes factors in this paper are conditional on the stated priors, and we do not draw physical conclusions from them alone.

We emphasize that the AIC/BIC and the Bayesian evidence are not required to agree in general: they are constructed from different underlying principles (an asymptotic, point-estimate-based penalty versus an integral over the full prior-weighted posterior) and can respond differently to the shape of the likelihood, particularly for parameters such as $b$ that are bounded by physical viability at $b=0$. Taken together, we conclude that, for the viable prior $0\leq b<3\sqrt3/4$, (i) for PPS the extra parameter does not improve the fit ($\Delta\chi^2_{\min}=+0.03$), AIC (marginally, $\Delta{\rm AIC}=+2.0$) and BIC (strongly, $\Delta{\rm BIC}=+7.5$) both favour $\Lambda$CDM, and the evidence is against the extended model for all tested priors ($\ln B=-1.5$ to $-0.1$); (ii) for PP, $\Delta\chi^2_{\min}=-5.3$ gives $\Delta{\rm AIC}=-3.3$, a mild preference for the Starobinsky model, but $\Delta{\rm BIC}=+2.2$, a marginal preference for $\Lambda$CDM: the two criteria disagree, so there is no clear preference, and $\ln B=+0.6$ to $+2.1$ depending on the prior; (iii) for Union3, $\Delta\chi^2_{\min}=-7.0$ gives $\Delta{\rm AIC}=-5.0$ and $\Delta{\rm BIC}=-2.8$, i.e.\ both criteria mildly favour the Starobinsky model, and $\ln B=+0.8$ to $+2.6$, a prior-dependent preference at most positive; (iv) for DESY5, $\Delta\chi^2_{\min}=-16.5$ gives $\Delta{\rm AIC}=-14.5$ (very strong) and $\Delta{\rm BIC}=-8.9$ (strong), and $\ln B=+2.4$ to $+6.6$, a preference for the Starobinsky model that persists for all tested priors. This last result is driven by the DESY5 supernova sample, whose likelihood prefers values of $b$ at or beyond the viability limit.

\begin{table}[hbt!]
\caption{Model-comparison statistics for the Starobinsky $f(R)$ model relative to $\Lambda$CDM. $\Delta X\equiv X_{\rm Star}-X_{\Lambda\rm CDM}$ throughout; $\ln B\equiv\ln\mathcal{Z}_{\rm Star}-\ln\mathcal{Z}_{\Lambda\rm CDM}$ is the log Bayes factor. Positive $\Delta\mathrm{AIC}$/$\Delta\mathrm{BIC}$ or negative $\ln B$ favour $\Lambda$CDM; negative $\Delta\mathrm{AIC}$/$\Delta\mathrm{BIC}$ or positive $\ln B$ favour the Starobinsky model. The row $Z$ gives $\sqrt{\Delta\chi^2}$ for the likelihood-ratio test of the nested model $b=0$ on the boundary (Sec.~\ref{s3}). {Since $\Lambda$CDM is nested at $b=0$, the exact statistic $\chi^2_{\min,\Lambda\rm CDM}-\chi^2_{\min,f(R)}$ cannot be negative; the PPS entry $\Delta\chi^2_{\min}=+0.03$ reflects the finite accuracy of the minimisation, and we use $T=0$ there, i.e.\ $Z=0$ and $p=1$.} All statistics refer to the runs with the viable prior $0\leq b\leq1.299$ ($b<3\sqrt3/4$). The Bayes factors use the finite flat priors of Sec.~\ref{s2} with $b\in[0,3\sqrt3/4)$, Eq.~\eqref{lnBprior}, and are conditional on them.}
\label{t2}
\centering

\begin{tabular}{ c | c | c | c | c }
\hline
Data & DR2+BBN+CC+PP & DR2+BBN+CC+PPS & DR2+BBN+CC+Union3 & DR2+BBN+CC+DESY5 \\
\hline
$\Delta\chi^2_{\min}$ & {$-5.28$} & {$+0.03$} & {$-7.03$} & {$-16.47$} \\
$\Delta\mathrm{AIC}$ & {$-3.28$} & {$+2.03$} & {$-5.03$} & {$-14.47$} \\
$\Delta\mathrm{BIC}$ & {$+2.19$} & {$+7.50$} & {$-2.78$} & {$-8.93$} \\
$Z$ (boundary LRT, one-sided) & {$2.3\sigma$} & {$0$} & {$2.7\sigma$} & {$4.1\sigma$} \\
$\ln B$ & {$+2.09$} & {$-1.08$} & {$+2.56$} & {$+6.57$} \\
$\sigma_{\ln B}$ (numerical) & {$0.05$} & {$0.04$} & {$0.07$} & {$0.06$} \\
$2\ln B$ (Jeffreys) & {$4.18$ (positive $f(R)$)} & {$-2.16$ (positive $\Lambda$CDM)} & {$5.11$ (positive $f(R)$)} & {$13.15$ (decisive $f(R)$)} \\
\hline
\end{tabular}
\end{table}{}

{
\begin{table}[hbt!]
\caption{Prior sensitivity of the Bayes factor $\ln B$ (Starobinsky vs $\Lambda$CDM), obtained by re-weighting the chains (Sec.~\ref{s3b}). The first block uses priors flat in $b$ on $[0,b'_{\max}]$; the second block uses priors flat in $\lambda=2/b$ on $[8/(3\sqrt3),\lambda_{\max}]$. The row $b\in[0,1.299]$ is the reference of Table~\ref{t2}.}
\label{t3}
\centering
\begin{tabular}{lcccc}
\hline
Prior on $b$ & PP & PPS & Union3 & DESY5 \\
\hline
flat, $[0,0.6]$ & $+0.99$ & $-0.39$ & $+1.03$ & $+2.44$ \\
flat, $[0,0.8]$ & $+1.50$ & $-0.62$ & $+1.57$ & $+4.03$ \\
flat, $[0,1.0]$ & $+1.84$ & $-0.82$ & $+2.04$ & $+5.32$ \\
flat, $[0,1.2]$ & $+2.03$ & $-1.00$ & $+2.41$ & $+6.23$ \\
flat, $[0,1.299]$ (reference) & $+2.09$ & $-1.08$ & $+2.56$ & $+6.57$ \\
\hline
flat in $\lambda$, $\lambda_{\max}=5$ & $+2.12$ & $-1.48$ & $+2.44$ & $+6.16$ \\
flat in $\lambda$, $\lambda_{\max}=10$ & $+1.51$ & $-0.62$ & $+1.76$ & $+5.28$ \\
flat in $\lambda$, $\lambda_{\max}=20$ & $+1.00$ & $-0.29$ & $+1.22$ & $+4.50$ \\
flat in $\lambda$, $\lambda_{\max}=50$ & $+0.57$ & $-0.15$ & $+0.77$ & $+3.54$ \\
\hline
\end{tabular}
\end{table}
}

\section{Conclusion}
\label{s4}

In this work, we have presented observational constraints on the 
Starobinsky $f(R)$ gravity model using a combination of DESI-DR2 BAO, 
BBN, CC, and four Type Ia supernova compilations: 
PP, PPS, Union3, and DESY5. The distortion parameter $b$, which quantifies the departure from  GR$+\Lambda$ (the $\Lambda$CDM limit), is sampled over its  physically viable domain $0\leq b<3\sqrt3/4$ (Sec.~\ref{s1}). Since $b\geq0$, the $\Lambda$CDM limit $b=0$ lies on the boundary of the parameter space, and we quote shortest $68\%$ credible intervals: for the DR2+BBN+CC+PPS combination the interval reaches the boundary ($b=0.278^{+0.075}_{-0.27}$, i.e.\ {the integrated upper limit} $b<0.35$ at $68\%$ CL), while for the DR2+BBN+CC+PP, DR2+BBN+CC+Union3, and DR2+BBN+CC+DESY5 combinations it does not ($b=0.89^{+0.40}_{-0.12}$, $b=0.967^{+0.33}_{-0.086}$, and $b=1.11^{+0.19}_{-0.049}$, respectively). A boundary-aware likelihood-ratio test gives one-sided significances of $2.3\sigma$, $2.7\sigma$ and $4.1\sigma$ for PP, Union3 and DESY5, and none for PPS. All results are obtained with the exact numerical solution of the background field equations, since the truncated expansion of Eq.~\eqref{Hz} deviates from it by $1.5\%$ (PP), $2.3\%$ (Union3) and $4.5\%$ (DESY5) at the posterior means, and by about $9\%$ at the upper end of the viable domain (Appendix~II). For PP, Union3 and DESY5 the upper $68\%$ limit of $b$ coincides with the viability limit $b=3\sqrt3/4$, so that these constraints express a preference for $b>0$ whose upper end is set by the viability condition, rather than a measurement of $b$.\\

The Hubble constant $H_0$ displays a clear dataset dependence, 
ranging from $67.36\pm0.51$ (DESY5) to $69.73^{+0.53}_{-0.45}$ (PPS) km s$^{-1}$ Mpc$^{-1}$, 
with the PPS combination yielding the highest value owing to its 
SH0ES Cepheid calibration. While this brings the model closer to 
the local distance-ladder measurement of $H_0$, the remaining 
dataset combinations return values broadly consistent with the 
Planck 2018 estimate, indicating that the Starobinsky model alone 
does not fully resolve the long-standing $H_0$ tension. A similar dependency on the dataset is also seen for the matter density parameter $\Omega_m$, supernova absolute magnitude $M_B$, and cold dark matter density parameter $\omega_{cdm}$, which are all statistically consistent for both models within {about $1.2$ times the quoted uncertainties, whereas $H_0$ is lower in the Starobinsky model than in $\Lambda$CDM for the same data by $1.3$--$1.6$ km s$^{-1}$ Mpc$^{-1}$ for PP, Union3 and DESY5 (a shift between two fits to the same data, not a discrepancy between independent estimates)}. It implies that the geometric correction introduced by $b$ has no significant effect on $\Omega_m$, $M_B$, $\omega_b$, $\omega_{cdm}$ and $t_0$, while it lowers $H_0$.\\

The results of the cosmographic analysis, computed as derived parameters from the same background model $H(z)$ and the same MCMC chains used for the primary constraints (rather than as an independent kinematic reconstruction), reveal that the deceleration $q_0$ and jerk $j_0$ parameters are consistent with the $\Lambda$CDM reference values ($j_0 = 1$ exactly, together with $q_0 = -1+\frac{3}{2}\Omega_{m0}$) for the PPS dataset only, while for PP, Union3 and DESY5 they are displaced ($q_0=-0.469$, $-0.458$, $-0.437$; $j_0=0.799$, $0.769$, $0.717$), as expected from the preference for $b>0$, with $j_0=1$ outside the $68\%$ range for these three combinations. The snap parameter ($s_0=-0.376$, $-0.350$, $-0.421$, $-0.504$ for PP, PPS, Union3, DESY5) is compatible with $s_0=1-\frac92\Omega_{m0}$ within $1\sigma$ for all four combinations. These values are computed from the exact derivatives of the background equations (Appendix~III), which avoids the bias of about $0.03$ in $j_0$ introduced by numerical differentiation of the interpolated $H(z)$. Two-dimensional posterior distributions in the ($b$, cosmographic parameters) plane, obtained with $b$ restricted to its physically viable domain $0\leq b<3\sqrt3/4$, are generally characterized by a one-sided fan-shaped structure that narrows sharply as $b\to0$ and widens as $b$ increases. This clearly shows that the cosmographic parameters are fixed close to the $\Lambda$CDM value, and a significant change in $b = 0$ cannot but lead to an observable change in the kinematic history of the universe expansion. Strong correlations between $H_0$, $q_0$, $j_0$, and $s_0$ further confirm that the existing $H_0$ tension is, by definition, related to the kinematics of the late-time universe, and different supernova compilations shift the posteriors in this parameter space.\\

Finally, the model-comparison analysis (Sec.~\ref{s3b}), performed with the exact background and the viable prior $0\leq b<3\sqrt3/4$, shows that for PPS the information criteria favour $\Lambda$CDM ($\Delta{\rm AIC}=+2.0$, $\Delta{\rm BIC}=+7.5$); for PP they give no clear preference ($\Delta{\rm AIC}=-3.3$, $\Delta{\rm BIC}=+2.2$); for Union3 they mildly favour the Starobinsky model ($\Delta{\rm AIC}=-5.0$, $\Delta{\rm BIC}=-2.8$); and for DESY5 they favour it ($\Delta\chi^2_{\min}=-16.5$, $\Delta{\rm AIC}=-14.5$, $\Delta{\rm BIC}=-8.9$). The Bayesian evidence, computed with finite flat priors including $b\in[0,3\sqrt3/4)$, gives $2\ln B=4.2$, $-2.2$, $5.1$ and $13.1$ for PP, PPS, Union3 and DESY5; it depends on the prior on $b$ (Table~\ref{t3}), and only for DESY5 does the evidence for the Starobinsky model persist for all tested priors ($\ln B=+2.4$ to $+6.6$), so we do not regard the Bayes factors as physical conclusions on their own. Taken together, these results show that the Starobinsky $f(R)$ model is a theoretically well-motivated and observationally viable extension of general relativity, statistically indistinguishable from $\Lambda$CDM at the background level for the PPS combination, with a preference for a departure from $\Lambda$CDM($b>0$) in the PP, Union3 and DESY5 combinations whose statistical significance is clear only for DESY5, and whose strength depends on the supernova sample, the PP, Union3 and DESY5 data preferring values of $b$ at or beyond the viability limit.

\section*{Declaration of competing interest}
The authors declare that they have no known competing financial
interests or personal relationships that could have appeared to influence
the work reported in this paper.

\section*{Data availability}
We employed the publicly available Pantheon Plus, Pantheon Plus SH0ES, Union3 and DESY5 supernova data, the Cosmic Chronometer (CC) data, the BBN data and the DESI-DR2 BAO data. The CC data are compiled from publicly available cosmic chronometer measurements in the literature, with a representative compilation accessible at \url{https://github.com/AhmadMehrabi/Cosmic_chronometer_data}. The Pantheon Plus, Pantheon Plus SH0ES and BBN data (distance moduli and covariance matrices) are publicly available on GitHub at \url{https://github.com/brinckmann/montepython_public/tree/3.6/montepython/likelihoods}, and the DESI-DR2 data on GitHub at \url{https://github.com/LauraHerold/MontePython_desilike/blob/main/likelihood/bao_desi_all/}. The Union3 and DESY5 data are publicly available on GitHub at \url{https://github.com/CobayaSampler/sn_data}. No additional datasets are used in this study. The material generated in this work (the modified \texttt{CLASS} background module, the background grid and its generation script, the exact-derivative cosmography routines, the analysis configurations and the pre-computed cosmography grid with the post-processing scripts; the raw chains are available on request) is publicly available in the archived release at \url{https://doi.org/10.5281/zenodo.24720598} (Zenodo, DOI 10.5281/zenodo.24720598).

\section*{acknowledgments}
The authors (AD \& AP) are thankful to Inter-University Centre for Astronomy \& Astrophysics (IUCAA), Pune, India, for providing support and facilities under the Visiting Associateship program. The author (S. Verma) is supported by a Senior Research Fellowship (UGC Ref No. 192180404148) from the University Grants Commission, Govt. of India. The authors gratefully acknowledge the reviewers and Editor for their helpful comments and recommendations, which have improved the work in its current form. \\

\hspace{6cm} \textbf{Appendix I: Triangle Contour}\\

\begin{figure}[hbt!]
    \centering
\includegraphics[width=0.9\linewidth]{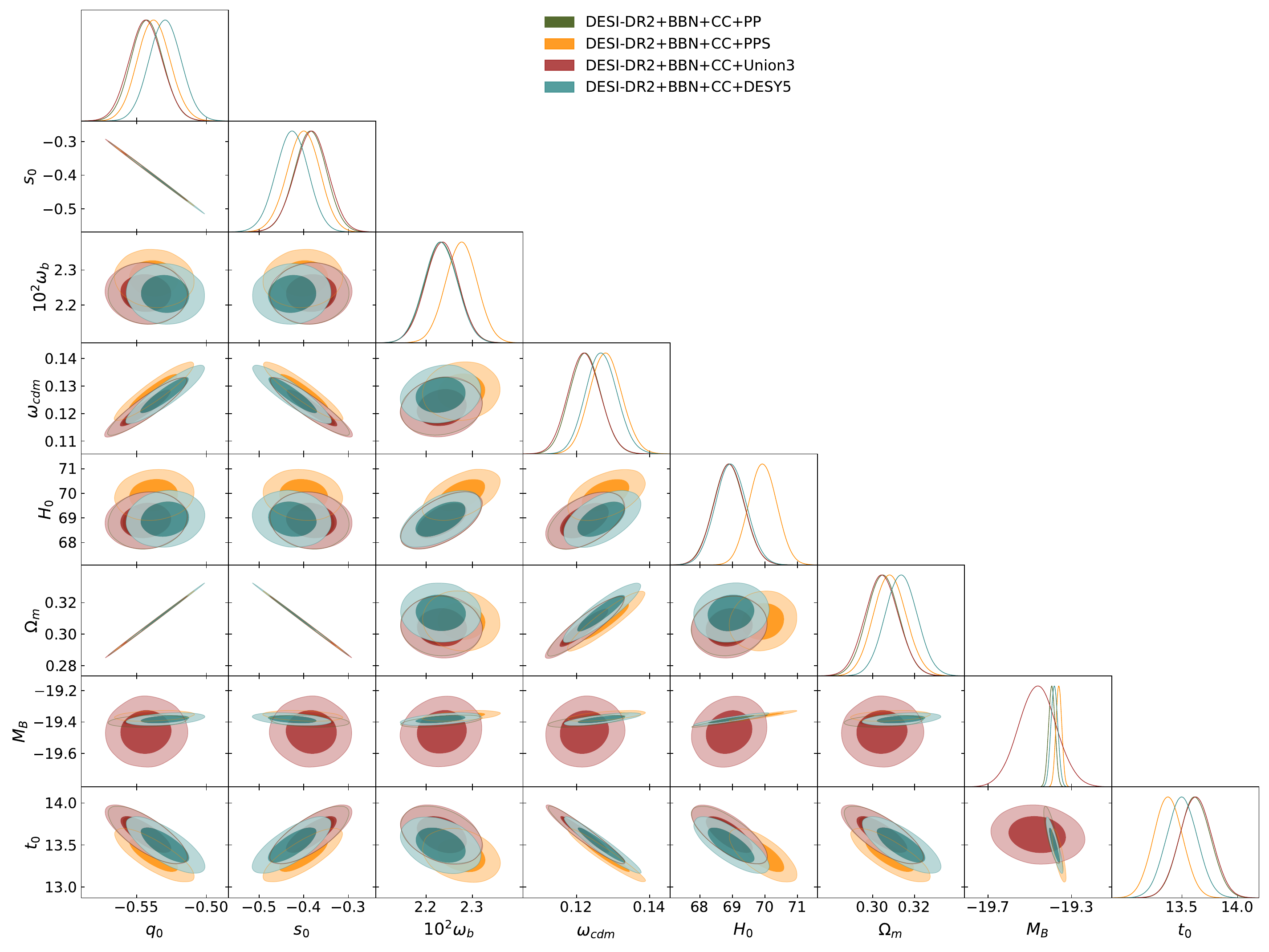}
    \caption{One-D posterior distributions and Two-D marginalized confidence regions ($68\%$CL and $95\%$CL) for all considered parameters presented in Table \ref{t1} for $\Lambda$CDM model}
    \label{f9}
\end{figure}

In this appendix, we present a triangular plot with One-D posterior distributions and Two-D marginalized confidence regions ($68\%$ CL and $95\%$ CL) for all considered parameters presented in Table \ref{t1} for $\Lambda$CDM model with different combination of data sets (see Figure \ref{f9}).

\newpage

\hspace{3cm} \textbf{Appendix II: Accuracy of the analytic expansion, Eq.~\eqref{Hz}}\\

\begin{figure}[hbt!]
    \centering
\includegraphics[width=0.52\linewidth]{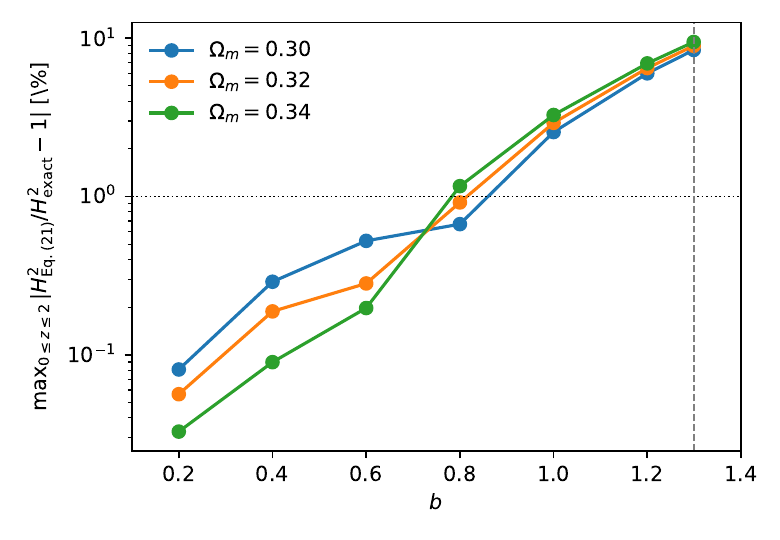}
    \caption{Maximum relative difference between Eq.~\eqref{Hz} and the exact numerical $H^2(z)$ over $0\leq z\leq2$, as a function of $b$, for $\Omega_m=0.30$, $0.32$ and $0.34$. The dotted line marks $1\%$; the dashed line marks the viability limit $b=3\sqrt3/4\simeq1.299$, the upper end of the viable domain.}
    \label{f10}
\end{figure}

Using the exact numerical background of Sec.~\ref{s2}, we compare Eq.~\eqref{Hz} with the exact solution for $H^2(z)$. Fig.~\ref{f10} shows the maximum relative difference over $0\leq z\leq2$ as a function of $b$, for three values of $\Omega_m$ spanning the posteriors. The error is below $1.2\%$ for $b\leq0.8$, but grows rapidly with $b$: $2.6$--$3.3\%$ at $b=1$, $6$--$7\%$ at $b=1.2$ and  $8.4$--$9.5\%$ at $b=3\sqrt3/4\simeq1.299$, the upper end of the viable domain, to which the figure is restricted. At the posterior means of Table~\ref{t1} the maximum errors are $0.13\%$ (PPS, $b=0.278$), $1.5\%$ (PP, $b=0.89$), $2.3\%$ (Union3, $b=0.967$) and $4.5\%$ (DESY5, $b=1.11$), reached at $z\simeq0.4$--$0.45$.\\

\hspace{3cm} \textbf{Appendix III: Exact computation of $q_0$, $j_0$ and $s_0$}\\

Table~\ref{t4} gives $q_0$, $j_0$ and $s_0$ obtained from Eq.~\eqref{eq:qjsY} by integrating Eq.~\eqref{ode} directly (with $N_i=-2$, the matter-era initial conditions of Sec.~\ref{s2}, and shooting to $Y(0)=1$) at the posterior means of $(\Omega_m,b)$ of Table~\ref{t1}. These are direct evaluations at those input pairs, not posterior averages, and they need not coincide with the marginalized means of the nonlinear derived quantities; the latter are quoted in Table~\ref{t1}. For all four pairs $j_0<1$, in particular for PPS, as it must be for $b>0$.

\begin{table}[hbt!]
\centering
\caption{Direct evaluation of $q_0$, $j_0$ and $s_0$ from Eq.~\eqref{eq:qjsY} at the posterior means of $(\Omega_m,b)$ of Table~\ref{t1}, and the marginalized posterior mean of $j_0$ of Table~\ref{t1}.}
\label{t4}
\begin{tabular}{|l|c|c|c|c|c|}
\hline
Dataset & $(\Omega_m,\,b)$ & $q_0$ & $j_0$ & $s_0$ & $\langle j_0\rangle$ (Table~\ref{t1})\\
\hline
PP     & $(0.3064,\,0.89)$  & $-0.4668$ & $0.7943$ & $-0.3452$ & $0.799$\\
PPS    & $(0.3088,\,0.278)$ & $-0.5297$ & $0.9931$ & $-0.3740$ & $0.980$\\
Union3 & $(0.3088,\,0.967)$ & $-0.4557$ & $0.7626$ & $-0.4066$ & $0.769$\\
DESY5  & $(0.3140,\,1.11)$  & $-0.4361$ & $0.7115$ & $-0.5111$ & $0.717$\\
\hline
\end{tabular}
\end{table}

\emph{Resolution tests.} At the four pairs of Table~\ref{t4}, repeating the integration with relative tolerances of $10^{-7}$ and $10^{-9}$ instead of a reference solution with $10^{-11}$--$10^{-12}$ changes $q_0$, $j_0$ and $s_0$ by at most $5.5\times10^{-7}$ and $3.2\times10^{-10}$, respectively. Starting the integration at $N_i=-3$ instead of $N_i=-2$ changes them by at most $1.4\times10^{-5}$ ($2.8\times10^{-6}$ for PP, $3.6\times10^{-6}$ for Union3 and $2.7\times10^{-6}$ for DESY5). As an independent step-size test, we compared $Y_0''$ and $Y_0'''$ with central finite differences of the integrated solution (of $Y'$ and of the right-hand side of Eq.~\eqref{ode}, respectively). With a step $h=0.02$ and $h=0.01$ in $N$ the differences are $1.6\times10^{-3}$ and $3.9\times10^{-4}$ for $Y_0''$ ($Y_0''\simeq2.8$) and $5\times10^{-3}$ and $1.3\times10^{-3}$ for $Y_0'''$ ($Y_0'''\simeq-8$), for all four pairs; they decrease by a factor $4$ when $h$ is halved, as expected for the $\mathcal{O}(h^2)$ error of the finite differences, so that the finite differences converge to the values obtained from the differential equation. \\

\emph{Comparison with numerical differentiation.} At $20$ posterior samples ($5$ per dataset combination, drawn at random after burn-in) the values of $q_0$ obtained by numerical differentiation of the interpolated $H(z)$ agree with the exact values to within $2\times10^{-4}$, whereas the numerically differentiated $j_0$ exceeds the exact $j_0$ by $0.025$--$0.033$ in every sample. Numerical differentiation of the interpolated background is thus biased high for $j_0$, and would give a spurious $j_0>1$ (about $1.01$) for PPS.

\end{document}